\documentclass[journal]{IEEEtran}
\usepackage{amsmath,amsfonts}
\usepackage{algorithmic}
\usepackage{algorithm}
\usepackage{array}
\usepackage[caption=false,font=normalsize,labelfont=sf,textfont=sf]{subfig}
\usepackage{textcomp}
\usepackage{stfloats}
\usepackage{url}
\usepackage{verbatim}
\usepackage{graphicx}
\usepackage{cite}
\usepackage{xcolor}
\usepackage{tabularx}
\newcommand{\dif}{\mathrm{d}}

\usepackage{acronym}

\acrodef{CW}{continuous wave}
\acrodef{PD}{photodiode}
\acrodef{MRM}{microring modulator}
\acrodef{SOI}{silicon-on-insulator}
\acrodef{ER}{extinction ratio}
\acrodef{FWHM}{full width at half-maximum}
\acrodef{DC}{direct current}
\acrodef{TPA}{two photon absorption}
\acrodef{FCA}{free carrier absorption}
\acrodef{FCD}{free carrier dispersion}
\acrodef{TLS}{tunable laser source}
\acrodef{OSA}{optical spectrum analyzer}
\acrodef{EDFA}{erbium-doped fiber amplifier}
\acrodef{FAU}{fiber array unit}
\acrodef{PC}{polarization controller}
\acrodef{ASE}{amplified spontaneous emission}
\acrodef{VNA}{vector network analyzer}
\acrodef{TE}{transverse electric}
\acrodef{NRZ}{non-return to zero}
\acrodef{IL}{insertion loss}
\acrodef{RF}{radio frequency}
\acrodef{IM-DD}{intensity modulation-direct detection}
\acrodef{FSR}{free spectral range}
\acrodef{FDE}{finite difference eigenmode}
\acrodef{OMA}{optical modulation amplitude}
\acrodef{TDEC}{transmitter dispersion and eye closure}
\acrodef{AWG}{arbitrary waveform generator}
\acrodef{PRBS}{pseudo-random binary sequence}
\acrodef{SOA}{semiconductor optical amplifier}
\acrodef{OBPF}{optical band-pass filter}
\acrodef{VOA}{variable optical attenuator}
\acrodef{OSNR}{optical signal-to-noise ratio}
\acrodef{RTO}{real-time oscilloscope}
\acrodef{BER}{bit error rate}
\acrodef{OCI-MSA}{optical compute interconnect multi-source agreement}
\acrodef{ISI}{intersymbol interference}
\acrodef{BDFA}{bismuth-doped fiber amplifier}

\begin{document}

\title{Nonlinear Dynamics of Silicon Microring Modulators}

\author{Erwan Weckenmann, Farshid Shateri, Alireza Geravand, Xingguo Xiao, Simon Levasseur and Wei Shi
\thanks{Erwan Weckenmann, Xingguo Xiao and Simon Levasseur are with the Center for Optics, Photonics and Lasers (COPL) and the Department of Electrical and Computer Engineering, Universit\'{e} Laval, Qu\'{e}bec, Canada.}%
\thanks{Alireza Geravand and Farshid Shateri are with WhalePiX Inc., Qu\'{e}bec, QC, Canada.}%
\thanks{Wei Shi is with the Center for Optics, Photonics and Lasers (COPL) and the Department of Electrical and Computer Engineering, Universit\'{e} Laval, Qu\'{e}bec, Canada, and also with WhalePiX Inc., Qu\'{e}bec, QC, Canada (e-mail: wei.shi@gel.ulaval.ca).}
}



\maketitle

\begin{abstract}
Silicon \acp{MRM} are key building blocks for high-density optical interconnects thanks to their compact footprint and low power consumption. However, their resonant operation makes them sensitive to optical nonlinearities that can induce self-heating, resonance drift, and potential performance degradation under elevated optical powers. In this work, we develop and experimentally validate a comprehensive dynamic modeling framework for silicon \acp{MRM} operating in regimes where modulation and optical nonlinearities coexist. The framework combines a round-trip field formulation with self-consistent treatments of two-photon absorption, free-carrier absorption, free-carrier dispersion, and Kerr nonlinearity, enabling the simultaneous analysis of cavity, carrier, and thermal dynamics across multiple time scales. The model reproduces experimentally observed nonlinear resonance behavior and provides a predictive tool for evaluating the impact of optical power, cavity Q-factor and source-resonance detuning on device performance. Using this framework, we identify the regimes in which nonlinear effects influence resonance biasing, bistability, and power handling, while showing that for high-speed \acp{MRM} with Q-factors typically of the order of $10^3$, nonlinear absorption and carrier-induced effects have a negligible impact on intrinsic modulation dynamics and device bandwidth. The proposed framework offers physical insight into the interaction between nonlinear optical mechanisms and optical modulation, and establishes a practical design and optimization tool for the development, stabilization, and operation of silicon \acp{MRM} across a broad range of applications.
\end{abstract}


\section{Introduction}\label{section:introduction}

\IEEEPARstart{T}{he} rapid growth of cloud computing and large-scale data centers for artificial intelligence and high performance computing workloads has led to an unprecedented demand for bandwidth density over disaggregated resources~\cite{Narayanan2021,Sevilla2022,Yoo2023}. Interconnect technologies have become the bottleneck of such growth, making optical links a key enabler for next-generation computing infrastructure. To sustain the continuous increase in network capacity while maintaining stringent constraints on power consumption and footprint, the utilization of optical interconnects became necessary and silicon photonics has emerged as a leading platform for datacenter interconnects, offering solutions for optical switches and transceivers~\cite{Yoo2023,Cheng2018,Shi2020,Khani2021}. In this context, silicon \acp{MRM} are among the most attractive modulation devices for optical interconnects because they offer a unique combination of small footprint, low drive voltage, and low energy consumption. Their resonant nature enables efficient electro-optic modulation using relatively small phase shifts, making them key building blocks for ultra-compact high-speed silicon photonic transmitters~\cite{Xu2005,Chan2023,Hu2023,Yuan2024,Geravand2025,Wang2026,Wang2026_2,Zhou2026,Bao2026,Geravand2026}. However, \acp{MRM} are highly sensitive to fabrication variations, local temperature changes, and self-heating effects. Maintaining the desired resonance wavelength therefore requires careful bias control, typically through integrated thermo-optic phase shifters~\cite{Dong2010,Parra2024} and feedback control mechanisms~\cite{Wang2022,Zanetto2023,Geravand2026,Musat2026,Shi2026}. As optical power increases, self-heating induced by absorption mechanisms can further modify the resonance position, adding complexity to the optimization of modulator performance.

The behavior of silicon microrings under high optical intensities has been extensively studied, with nonlinear mechanisms such as \ac{TPA}, \ac{FCA}, \ac{FCD}, known to modify the resonance characteristics of the cavity~\cite{Carmon2004,Priem2005,Xu2006,Johnson2006,deCea2019}. In passive resonators, these mechanisms can lead to resonance distortion, bistability, and self-pulsation. While such effects are well understood in static operation, their influence on the dynamic performance of high-speed silicon \acp{MRM} remains less clear. Recent studies have investigated the impact of nonlinear effects on the static characteristics of silicon \acp{MRM} and have reported electro-optic bandwidth increase under increased optical power~\cite{Chen2023,Shateri2024}. However, it remains unclear whether these observations originate from fundamental changes in the modulator dynamics or simply from thermal shifts of the operating point. So far, such study of the different nonlinear mechanisms on an active device was conducted under relatively low modulation speed of 0.5~Gbaud~\cite{deCea2019}, which does not necessarily reflect the same dynamics happening at higher modulation speeds of tens of Gbaud and beyond. As modulation formats evolve toward higher symbol rates and link architectures increasingly rely on high optical powers to maximize link budgets~\cite{Zhou2020}, understanding the power-handling capability of high-speed silicon \acp{MRM} becomes increasingly important.

In this work, we investigate the nonlinear dynamics of silicon \acp{MRM} operating under high optical input powers. We develop a comprehensive time-domain model that combines a round-trip field description of the cavity with self-consistent treatments of \ac{TPA}, \ac{FCA}, \ac{FCD} and Kerr nonlinearity. The model captures the coupled evolution of the intracavity field, free-carrier population, and temperature, enabling the study of nonlinear phenomena across their respective time scales. Experimental measurements performed on a high-speed silicon \ac{MRM} are used to validate the model. Using the developed framework, we first quantify the contribution of each nonlinear mechanism to the static and dynamic behavior of the studied device, showing that for high-speed silicon \acp{MRM} with Q-factors typical of optical interconnect applications, nonlinear absorption and carrier-induced effects have a negligible impact on modulation dynamics and electro-optic bandwidth. We then extend the analysis to a broader design space encompassing Q-factor, optical input power, and source-resonance detuning, providing practical insights into power handling, resonance biasing and stabilization, and design optimization.

\section{Silicon microring modulator dynamics}\label{section:SiMRMdynamics}

In this section, we will study the physical principles describing the evolution of an optical wave in an \ac{MRM} and the induced nonlinear mechanisms when a relatively high optical power is used. The dynamics of the different involved mechanisms will finally be implemented in a comprehensive model.

\subsection{Physical principles}\label{section:physics}

\begin{figure}
    \centering
    \includegraphics[width=1\linewidth]{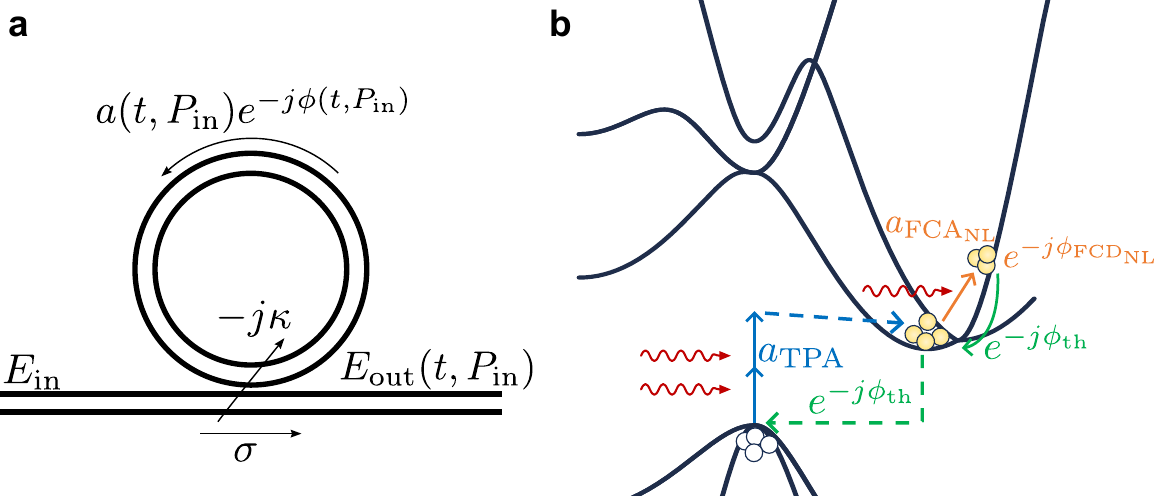}
    \caption{Silicon microring modulator physical mechanisms. (a)~Schematic representation of the device involving the modulated terms weighting the electric field and their dependencies. (b)~Nonlinear mechanisms happening in silicon over the energy bands with the corresponding round-trip phase and attenuation terms.}
    \label{fig:MRMschematic_NL}
\end{figure}

In the following, we will consider the theory for an all-pass microring as represented in Fig.~\ref{fig:MRMschematic_NL}(a), and compare the theoretical results with the experimental measurements on the device described in appendix~\ref{appendix:device}. The transfer function of an all-pass microring can be described by three parameters: the coupling coefficient, either defined by the field cross-coupling $\kappa$ or self-coupling $\sigma$, where no coupling losses are considered, hence satisfying $\kappa^2+\sigma^2=1$, the intracavity loss defined by the round-trip field attenuation $a$ and the round-trip phase shift $\phi$. Together, these parameters give a transfer function $S$ that can be expressed from the transfer matrix formalism~\cite{Heebner2008}:
\begin{equation}
    S = \frac{E_{\rm{out}}}{E_{\rm{in}}} = \frac{\sigma-ae^{-j\phi}}{1-\sigma ae^{-j\phi}}.
    \label{eq:statictf}
\end{equation}
The power transmission defined as $\left|S\right|^2$ shows a well-known Lorentzian dip shape, whose \ac{FWHM} determines the Q-factor of the microring~\cite{Bogaerts2012}. It accurately describes the transmission as a function of the wavelength when considering a \ac{CW} as the input electric field.

Since silicon crystals possess inversion symmetry, the lowest order nonlinear effects originate from the third-order susceptibility. Obtaining an electro-optic effect in silicon is therefore achieved by doping waveguides to form p-n or p-i-n junctions, where the carriers interact with the guided optical mode via \ac{FCD} and \ac{FCA}~\cite{Soref1987}. These effects imply refractive index variation, or equivalently, phase variation, as well as loss variation. Silicon modulators exploit carrier depletion in p-n junctions when a reverse voltage is applied, allowing high-speed operation.

The relatively large third order susceptibility of silicon can potentially lead to various nonlinear processes inside the cavity. Silicon has a large Kerr coefficient, $n_2 = 4.84 \times10^{-18}$~m$^2$/W at 1550~nm~\cite{Bristow2007}, about two orders of magnitude larger than that of silica. The silicon band structure is conducive to the manifestation of \ac{TPA}, \ac{FCA} and \ac{FCD}. These nonlinear mechanisms in silicon have been described before in several works~\cite{Xu2006,Johnson2006,deCea2019}, and are depicted in Fig.~\ref{fig:MRMschematic_NL}(b). It is well known that \ac{TPA} is a mechanism that appears relatively easily in silicon as it causes an electronic transition from the valence band to the conduction band. The nonlinear loss due to \ac{TPA} is proportional to the optical intensity $I$ through $\alpha_{\rm{TPA}}=\beta I$, where $\beta$ is the \ac{TPA} coefficient. Because silicon has an indirect band gap, this transition is phonon-assisted and generates heat for relaxation. Some of the generated electron-hole pairs recombine and some of them, through \ac{FCA}, transit to other energy levels, which further increases the loss. The generated free carriers also change the refractive index of silicon through \ac{FCD}. The combination of modulation via an applied voltage and the nonlinear effects make the phase and attenuation terms dependent on time and input power.

\subsection{Modulation dynamics}\label{subsection:moddynamics}

The transfer function given by \eqref{eq:statictf} describes well the transmission of a \ac{CW}, making it reliable for extraction of parameters from static measurements, but becomes limited when phase and absorption are being modulated, as no decay effect is taken into account. A way to model the dynamics that can happen at different time scales is to implement the model presented in \cite{Sacher2008}. Its advantage is that it can consider phase, loss and coupling modulations at the same time, using the same parameters as in \eqref{eq:statictf}. Assuming phase and loss modulations for this study, the dynamic transmission function can be written as
\begin{align}
\begin{split}
    S(t) &= \sigma - a(t)e^{-j\phi(t)}\\
    &+ \sum_{k=1}^{+\infty}\sigma^k\left[\sigma-a(t-k\tau_r)e^{-j\phi(t-k\tau_r)}\right]\\
    &\times\prod_{m=0}^{k-1}a(t-m\tau_r)e^{-j\phi(t-m\tau_r)},
\end{split}
\label{eq:dynamicMRMtrans}
\end{align}
where $\tau_r$ is the round-trip propagation time defined as
\begin{equation}
    \tau_r = \frac{2\pi R n_g}{c},
\end{equation}
where $R$ is the ring radius, $n_g$ is the group index and $c$ is the speed of light in vacuum. At the time $t$, this transmission function adds every previous round-trip contribution of the electric field, which are represented by each iteration of the series, which translates the memory effect of the cavity~\cite{Dube-Demers2015}.

\Ac{FCD} and \ac{FCA} are also known to give voltage responses on the phase and loss terms that are nonlinear. To include these nonlinear responses, $\phi(t)$ and $a(t)$ are mapped over the applied voltage $V(t)$, which can be done by using polynomial fits, described by the parameters noted $p_{\phi}$ and $p_a$ that correspond to the polynomial coefficients used as inputs in the model. Their values are extracted from the measured static transfer functions under low optical power at different reverse \ac{DC} voltages. In our study, a linear variation is considered since the measured phase shift through \ac{DC} measurements is relatively linear over the used voltage range, but the parameters can be expanded to multiple coefficients for higher polynomial orders if a high voltage swing is used in other cases. Hence, the interaction between the free carriers and the optical mode is empirically included in the model. The model also takes as inputs the ring and wavelength parameters, such as the self-coupling coefficient $\sigma$, and the wavelength detuning between the source and the resonance, denoted by \mbox{$\delta\lambda=\lambda_{\rm{source}}-\lambda_{\rm{resonance}}$} and defined at the applied \ac{DC} bias.

Furthermore, the numerical implementation of \eqref{eq:dynamicMRMtrans} is achieved by finding a sufficient convergence over a certain number of iterations of the series (implemented as a finite summation). The required number of iterations to meet the convergence criterion directly depends on the Q-factor as the field amplitude decays over a larger number of round-trips for higher Q-factors. Such convergence is therefore ensured in each simulation run.

\subsection{Nonlinear dynamics}\label{subsection:nldynamics}

As presented in the previous sections, modulation from the applied voltage as well as nonlinear mechanisms make round-trip phase and attenuation time-dependent. Each mechanism can be described by a specific term. \Ac{TPA} can be translated in a specific field attenuation coefficient $a_{\rm{TPA}}(t)$. Due to heat generation, the silicon refractive index increases at a rate of $\dif n/\dif T = 1.86\cdot 10^{-4}$~K$^{-1}$ at 1550~nm. This means that for only a few degrees of temperature increase, the added phase shift is high enough to induce an observable shift of the resonance wavelength. This implies an additional thermal phase shift term that we can note $\phi_{\rm{th}}(t)$. The additional \ac{FCA} and \ac{FCD} induced by the nonlinear mechanisms introduce a new attenuation coefficient $a_{\rm{FCA_{NL}}}(t)$ and a new phase shift $\phi_{\rm{FCD_{NL}}}(t)$. The phase shift induced by the Kerr nonlinearity can be added too, which is defined by $\phi_K(t) = \frac{4\pi^2 R}{\lambda}n_2 I(t)$. Thus, the total round-trip field attenuation and phase shift can be written as
\begin{align}
    a(t) &= a_{\rm{FCA_L}}(t) a_{\rm{TPA}}(t) a_{\rm{FCA_{NL}}}(t),\label{eq:a_tot}\\
    \phi(t) &= \phi_{\rm{FCD_L}}(t) + \phi_{\rm{th}}(t) + \phi_{\rm{FCD_{NL}}} (t) + \phi_K(t),\label{eq:phi_tot}
\end{align}
where $a_{\rm{FCA_L}}$ and $\phi_{\rm{FCD_L}}$ represent the linear contributions due to the propagation and the applied voltage, induced by \ac{FCA} and \ac{FCD}. Note that $a_{\rm{FCA_L}}$ also includes potential scattering and bending loss but these cannot be measured independently of the \ac{FCA} contribution. Nonetheless, scattering and bending loss contributions (1--3~dB/cm) are negligible compared to \ac{FCA} (typically tens to a hundred dB/cm depending on the doping concentrations). In absence of applied voltage, we will note $a_{\rm{FCA_L}}(V=0)=a_0$, corresponding to the extracted attenuation coefficient from static characterizations.

The different mechanisms finally affect two physical elements: temperature, expressed as $\Delta T$ (relative to the room temperature) and free carriers concentration $\Delta N$. Their respective dynamics can be described in a system of first order differential equations in time domain, such as
\begin{align}
    \frac{\dif \Delta T(t)}{\dif t} &= \frac{\Gamma_{\rm{th}}}{\rho C V_R}P_A(t) - \gamma_{\rm{th}}\Delta T(t),\label{eq:dDTdt}\\
    \frac{\dif \Delta N(t)}{\dif t} &= \frac{\Gamma_c\beta\lambda c}{2hn_g^2V_{c}^2}U^2(t) - \gamma_N \Delta N(t),\label{eq:dNdt}
\end{align}
where $\Gamma_{\rm{th}}$ and $\Gamma_c$ are confinement factor describing the fractional energy overlap of the mode with the temperature variation and carrier concentration variation, respectively~\cite{Johnson2006}. $\rho$ is the silicon density at room temperature, $C$ is the silicon heat capacity at room temperature, $V_R$ is the ring effective volume, $\gamma_{\rm{th}}$ is the temperature decay rate, $h$ is the Planck constant, $V_c$ is the effective volume relating the energy to the mode-averaged density of \ac{TPA}-generated free carriers, $\gamma_N$ is the free carrier decay rate, $P_A$ is the absorbed power in the cavity and $U$ is the energy stored in the cavity. $\gamma_N$ is an effective carrier-removal rate that accounts for electron-hole recombination, diffusion of the carriers out of the optical mode and their drift in the junction field (sweep-out) under reverse bias. Treating $\gamma_N$ as a constant assumes a fixed bias and a photo-generated carrier density well below the doping level, so that the mobile carriers in transit do not significantly reduce the junction field that sweeps them out.

$U$ can be expressed as a function of the transmission function and input power $P_{\rm{in}}$ such as
\begin{equation}
    U(t) = \left|S(t)-\sigma\right|^2 \frac{e^{\gamma(t)\tau_r}-1}{\kappa^2\,\gamma(t)}\, P_{\rm in},
    \label{eq:U}
\end{equation}
where
\begin{equation}
    \gamma(t) = \gamma_{\rm{L}}(t)+\gamma_{\rm TPA}(t)+\gamma_{\rm{FCA_{NL}}}(t).
    \label{eq:gamma}
\end{equation}
$\gamma_{\rm{L}}$, $\gamma_{\rm{TPA}}$ and $\gamma_{\rm{FCA_{NL}}}$ are the energy decay rates in the cavity due to linear propagation loss (intrinsic induced by \ac{FCA} corresponding to $a_{\rm{FCA_L}}(t)$), nonlinear contributions of \ac{TPA} and \ac{FCA}, respectively. These decay rates can be expressed as
\begin{align}
    \gamma_{\rm{L}}(t) &= -\frac{c\ln(a_{\rm{FCA_L}}(t))}{\pi Rn_g},\label{eq:gamma_lin}\\
    \gamma_{\rm{TPA}}(t) &= \frac{\Gamma_{\rm{TPA}}\beta c^2}{n_g^2 V_{\rm{TPA}}}U(t),\label{eq:gamma_TPA}\\
    \gamma_{\rm{FCA_{NL}}}(t) &= \frac{c}{n_g}\left[\Delta\alpha_{\rm{e}}+\Delta\alpha_{\rm{h}}\right]\Delta N(t),\label{eq:gamma_FCA}
\end{align}
where $\Delta\alpha_{\rm{e,h}}$ represent the absorption variations with respect to the free electrons and holes concentrations as defined in \cite{Soref1987}. The confinement factors and effective volumes weight the mode profile by the power of the local field at which each process acts. With $I\propto|E|^2$, the thermo-optic effect scales as $|E|^2$, defining $\Gamma_{\rm th}$. \ac{TPA} scales as $I^2\propto|E|^4$, which defines $\Gamma_{\rm TPA}$ and $V_{\rm TPA}$. Free carriers are generated by \ac{TPA} ($\propto|E|^4$) and act on the mode through \ac{FCA} and \ac{FCD} ($\propto|E|^2$), so their effective density is weighted by $|E|^6$, which defines $\Gamma_c$ and $V_c$. By contrast, $V_R$ is a thermal volume: heat diffuses beyond the optical mode, so it is several times larger than $V_{\rm TPA}$ and is extracted from the measured thermal shift per absorbed power. The absorbed power $P_A$ inside the cavity can be written as a function of $U$ such as
\begin{equation}
    P_A(t) = \gamma(t)U(t).
    \label{eq:P_A}
\end{equation}

Finally, from \eqref{eq:dDTdt} and \eqref{eq:dNdt}, we can write the added nonlinear phase terms as
\begin{align}
    \phi_{\rm{th}}(t) &= \frac{4\pi^2 R}{\lambda}\frac{\dif n}{\dif T}\Delta T(t),\label{eq:phi_th}\\
    \phi_{\rm{FCD_{NL}}}(t) &= \frac{4\pi^2 R}{\lambda}\left[\Delta n_{\rm{e}}\Delta N(t) + \Delta n_{\rm{h}}\Delta N^{0.8}(t)\right],
    \label{eq:phi_nl}
\end{align}
where $\Delta n_{\rm{e,h}}$ represent the index variations with respect to the free electrons and holes concentrations. The dependency with a power of 0.8 on the carrier concentration term for the holes dispersion was defined in \cite{Soref1987} as well. The Kerr phase shift term can be rewritten as a function of the cavity energy and its interaction with the mode, such as
\begin{equation}
    \phi_K(t) = \frac{4\pi^2 R}{\lambda} \frac{\Gamma_{K}n_2 c}{n_g V_K}U(t),
    \label{eq:phi_K}
\end{equation}
The Kerr phase shift shares the $|E|^4$ weighting of \ac{TPA}, both originating from the third-order susceptibility of silicon, hence we assume $\Gamma_K = \Gamma_{\rm TPA}$ and $V_K = V_{\rm TPA}$. The added field attenuation terms can also be deduced:
\begin{align}
    a_{\rm{TPA}}(t) &= e^{-\frac{\tau_r}{2}\gamma_{\rm{TPA}}(t)},\\
    a_{\rm{FCA_{NL}}}(t) &= e^{-\frac{\tau_r}{2}\gamma_{\rm{FCA_{NL}}}(t)}.
    \label{eq:a_nl}
\end{align}
Table~\ref{table:physicalparams} summarizes all the introduced physical parameters used in this study, as well as the ring parameters, including their values and units. We consider an \ac{MRM} operating in the C band, whose round-trip attenuation coefficient and coupling parameter were extracted from a static characterization described in appendix~\ref{appendix:device} and fitted using \eqref{eq:statictf}.

\begin{figure}
    \centering
    \includegraphics[width=1\linewidth]{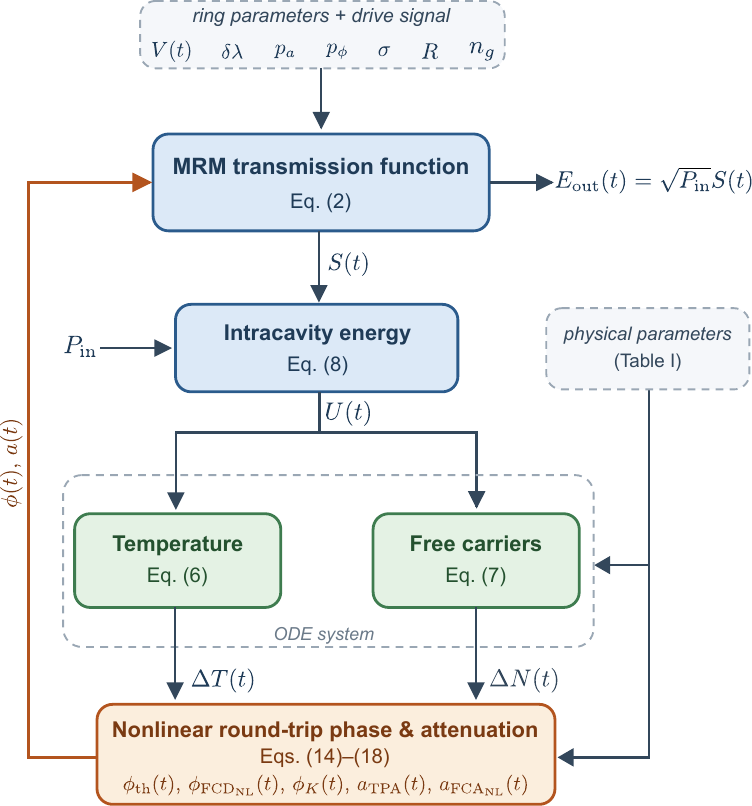}
    \caption{Block diagram of the model's implementation. The transmission function and nonlinear phase and attenuation terms are calculated back and forth until convergence. ODE: ordinary differential equation.}
    \label{fig:MRM_model-diagram}
\end{figure}

As stated previously, the nonlinear mechanisms have a direct influence on the temperature $\Delta T(t)$ and free carriers concentration $\Delta N(t)$. Both their dynamics are influenced by the energy $U(t)$ inside the cavity, which itself translates the squared amplitude of the electric field according to \eqref{eq:U}. Therefore, the transmission function $S(t)$ has to be computed with $\Delta T(t)$ and $\Delta N(t)$ in a common system. Fig.~\ref{fig:MRM_model-diagram} shows the full block diagram describing how the system is solved. In an iterative process, the time-domain transmission function is calculated and the differential equations~\eqref{eq:dDTdt} and \eqref{eq:dNdt} are numerically solved using a Runge-Kutta method using MATLAB built-in ODE suite~\cite{Shampine1997}. Back and forth, the transmission function is updated according to the newly calculated nonlinear phase and attenuation terms, then the temperature and free carriers concentration are calculated again. Over the iterations, a convergence is obtained and the final output electric field is calculated as $E_{\rm{out}}(t) = \sqrt{P_{\rm{in}}}S(t)$.

\begin{table*}
    \caption{Physical and ring parameters used in the model.}
    \centering
    \small
    \begin{tabularx}{\textwidth}{@{}lllXl@{}}
    \hline
    \textbf{Notation} & \textbf{Value} & \textbf{Unit} & \textbf{Definition} & \textbf{Source} \\
    \hline
    $\dif n/\dif T$         & $1.86 \times 10^{-4}$  & K$^{-1}$     & Thermo-optic coefficient & \cite{deCea2019} \\
    $\Delta n_{\rm e}$      & $-8.8 \times 10^{-22}$ & cm$^{3}$     & Index change per free-electron density & \cite{Soref1987} \\
    $\Delta n_{\rm h}$      & $-8.5 \times 10^{-18}$ & cm$^{2.4}$   & Index change per free-hole density & \cite{Soref1987} \\
    $\Delta\alpha_{\rm e}$  & $8.5 \times 10^{-18}$  & cm$^{2}$     & Absorption change per free-electron density & \cite{Soref1987} \\
    $\Delta\alpha_{\rm h}$  & $6 \times 10^{-18}$    & cm$^{2}$     & Absorption change per free-hole density & \cite{Soref1987} \\
    $\Gamma_c$              & 0.9638                 & --           & Free-carrier confinement factor & FDE \\
    $V_c$                   & $1.0846 \times 10^{-17}$ & m$^{3}$    & Free-carrier effective volume & FDE \\
    $\Gamma_{\rm TPA}$      & 0.9133                 & --           & TPA confinement factor & FDE \\
    $V_{\rm TPA}$           & $1.2742 \times 10^{-17}$ & m$^{3}$    & TPA effective volume & FDE \\
    $\Gamma_{\rm th}$       & 0.7371                 & --           & Thermal confinement factor & FDE \\
    $V_R$                   & $6.402 \times 10^{-17}$  & m$^{3}$      & Ring effective thermal volume & DC measurement \\
    $\gamma_N$              & $1 \times 10^{10}$     & s$^{-1}$     & Effective carrier-removal rate & \cite{deCea2019} \\
    $\gamma_{\rm th}$       & $2.4 \times 10^{6}$    & s$^{-1}$     & Temperature decay rate & \cite{deCea2019} \\
    $\rho$                  & $2.33 \times 10^{3}$   & kg/m$^{3}$   & Silicon density (room temperature) & \cite{Sze1981} \\
    $C$                     & 714                    & J/(kg$\cdot$K) & Silicon heat capacity (room temperature) & \cite{Chase1998} \\
    $\beta$                 & $8.4 \times 10^{-12}$  & m/W          & TPA coefficient & \cite{deCea2019} \\
    $n_2$                   & $4.84 \times 10^{-18}$ & m$^{2}$/W    & Nonlinear index of silicon & \cite{Bristow2007} \\
    $c$                     & 299\,792\,458          & m/s          & Speed of light in vacuum & SI \\
    $h$                     & $6.626 \times 10^{-34}$ & J$\cdot$s   & Planck constant & SI \\
    $R$                     & 10                     & $\mu$m       & Ring radius & Design \\
    $\sigma$                & 0.9224                 & --           & Self-coupling coefficient & DC measurement \\
    $a_0$      & 0.9422                 & --           & Linear round-trip field attenuation in absence of applied voltage & DC measurement \\
    $n_g$                   & 3.9                    & --           & Group index & DC measurement \\
    $p_a$                   & $-1.1 \times 10^{-3}$  & V$^{-1}$     & Linear variation of the round-trip field attenuation with voltage & DC measurement \\
    $p_{\phi}$              & $-1.41 \times 10^{-2}$ & rad/V        & Linear variation of the round-trip phase with voltage & DC measurement \\
    \hline
    \end{tabularx}
    \\[2pt]
    \footnotesize DC measurements performed at low power; FDE: finite-difference eigenmode simulation; SI: International System of Units.
    \label{table:physicalparams}
\end{table*}

\section{Results}\label{section:results}

\subsection{Transient response simulation}\label{subsection:transientresp}

\begin{figure}
    \centering
    \includegraphics[width=1\linewidth]{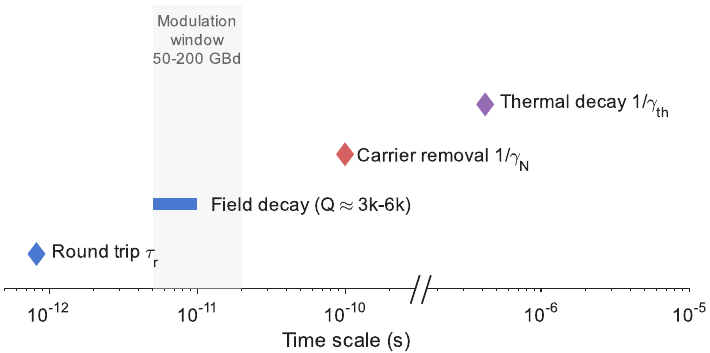}
    \caption{Time scale representation of the different time constants involved in the \ac{MRM} dynamics.}
    \label{fig:timescales}
\end{figure}

The nonlinear dynamics coming from \ac{TPA}, \ac{FCA} and \ac{FCD} can have different influences on the modulated optical wave depending on the modulation speed and the frequency components contained in the modulation signal. Several data transmission demonstrations were reported using silicon \acp{MRM} at symbol rates exceeding 100~Gbaud~\cite{Chan2023,Hu2023,Yuan2024,Geravand2025,Wang2026,Zhou2026,Geravand2026}. Typically, with the current achieved symbol rates and modulation efficiencies obtained using a simple vertical p-n junction, an optimized trade-off between the modulation efficiency and the electro-optic bandwidth can be found with designs leading to Q-factors ranging from about 3000 to 6000, which corresponds to field decay times from 5~ps to 10~ps. The nonlinear mechanisms can be compared with this time scale. The temperature decays at $\gamma_{\rm th} = 2.4\times10^{6}$~s$^{-1}$ (response time of about 0.4~$\mu$s), so the thermal red shift is a slow mechanism that acts as an additional heater bias on the \ac{MRM}, as observed in the static transmission measured by wavelength sweeping. In contrast, \ac{TPA} (and the Kerr effect) respond quasi-instantaneously to the intracavity energy, so that $a_{\rm TPA}(t)$ follows the modulation dynamics. The added \ac{FCA} loss is instead proportional to the carrier density $\Delta N(t)$, which builds up through \ac{TPA} generation and decays at the effective removal rate $\gamma_N$. Equation~\eqref{eq:dNdt} describes a low-pass filter on $U^2$ with a cut-off frequency $\gamma_N/2\pi$. For $\gamma_N = 10^{10}$~s$^{-1}$, the carrier lifetime $1/\gamma_N = 100$~ps. Then, isolated symbols are smoothed out for symbol rates beyond 10~Gbaud, while long runs of identical symbols are followed, which can introduce pattern-dependent effects. Fig.~\ref{fig:timescales} represents on a time scale the different dynamics involved. The modulation window, 50--200~GBd (symbol periods of 5--20~ps), is chosen to cover the field decay times of typical \acp{MRM} (5--10~ps for \mbox{$Q \approx 3\,000$--$6\,000$} at 1550~nm) and extends to twice their upper value. Subsequently, the question is if these mechanisms involve enough absorption to see a significant change of the total intracavity loss $a(t)$, which could change the time decay and then the optical bandwidth, as well as the resonance depth because of the changed balance with the coupling strength. \ac{FCD} could also induce a blue shift of the resonance since additional free carriers are present, which decreases the refractive index.

\begin{figure*}
    \centering
    \includegraphics[width=1\linewidth]{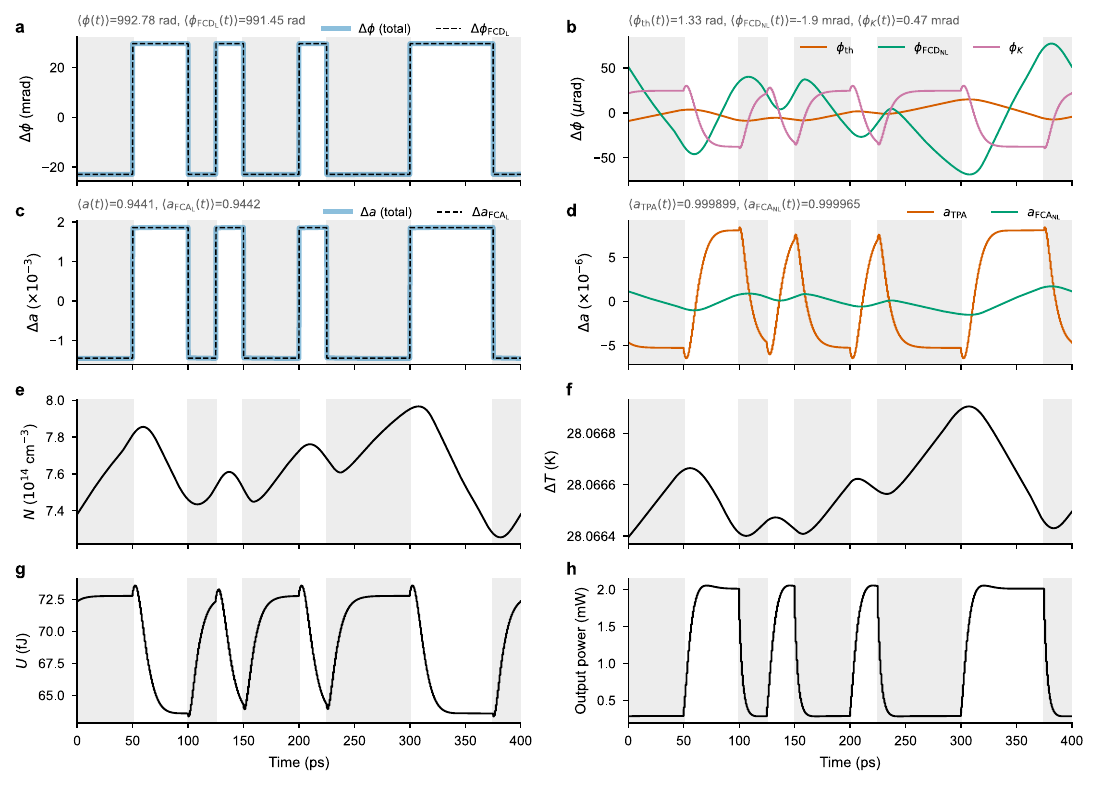}
    \caption{Transient response simulation. (a)~Variation of the total round-trip phase and the phase shift induced by the applied voltage; (b)~variation of the phase terms induced by the thermal dynamics, carrier dynamics and Kerr shift; (c)~variation of the total round-trip attenuation and the attenuation induced by the applied voltage; (d)~variation of the attenuation terms induced by \ac{TPA} and \ac{FCA}; (e)~carrier concentration variation; (f)~temperature variation; (g)~intracavity energy; (h)~output optical power. Average values of the round-trip phase and attenuation terms are included besides their variations.}
    \label{fig:sim_transient}
\end{figure*}

In order to study the impact of the different nonlinear mechanisms on the modulation dynamics, we simulated the \ac{MRM} with an input power of 10~dBm, operating with a detuning parameter close to the resonance for the purpose of having a lot of power staying in the cavity, more precisely at a detuning parameter of 2.02~nm, corresponding to an \ac{IL} operating point of about 10~dB. The detuning parameter of 2.02~nm is relative since the resonance actually shifted due to a phase shift induced by the described physical mechanisms. A \ac{NRZ} modulation signal at 40~Gbaud is applied. Since a relatively high sampling frequency has to be chosen to include the fast dynamics of the \ac{MRM}, a relatively small number of symbols can be computed because of the limited available memory. Hence, no metric such as bit error rate will be evaluated. However, a few bit transitions can show the impact of the different mechanisms on their amplitude. We transmit the 16-bit sequence "1100101101110001". The p-n junction is biased at $-2$~V and the voltage amplitude is fixed at 3~$\rm{V_{pp}}$. Fig.~\ref{fig:sim_transient}(a)-(d) show the different contributions of every round-trip phase and attenuation terms as well as their total, through their variation (noted as $\Delta\phi$ and $\Delta a$) and their average values. We can see that the thermal phase contribution $\phi_{\rm{th}}(t)$ is indeed too slow to be influenced by the modulation signal. In consequence, this term does not have enough time, on the signal's time scale, to vary much and stays at an offset of around 1.33~rad, which translates a resonance red shift of 2.07~nm (we can deduce from this calculated resonance shift that the actual detuning after the resonance shift is $-50$~pm). We can observe this offset added to $\phi_{\rm{FCD_L}}(t)$ on the average total phase shift $\langle\phi(t)\rangle$. Concerning the phase shift induced by \ac{FCD} and Kerr effect, \ac{FCD} phase shift is four times higher than the Kerr phase shift, but both contributions remain globally negligible as their calculated average values are $\langle\phi_{\rm{FCD_{NL}}}(t)\rangle = -1.9$~mrad and $\langle\phi_K(t)\rangle = 0.47$~mrad. Since the only other contribution to the phase shift is the slow thermal contribution, this means that the involved nonlinear mechanisms do not have a significant impact on the phase modulation dynamics. The only observable effect is the thermal phase shift, which compared to the modulation time scale, can simply be seen as an additional heater bias. The same observation can be done on the round-trip attenuation when comparing linear and nonlinear contributions. The total round-trip attenuation $a(t)$ is governed by the linear propagation loss and the modulation, represented by $a_{\rm{FCA_L}}(t)$, while \ac{TPA} and \ac{FCA} represent minor contributions, with negligible amplitudes and average values of $\langle a_{\rm{TPA}}(t)\rangle \approx 0.999899$ and $\langle a_{\rm{FCA_{NL}}}(t)\rangle \approx 0.999965$. The nonlinear absorption terms hence represent an average added round-trip loss of 0.001~dB only. Since the studied \ac{MRM} is over-coupled, increasing the loss in the cavity increases the resonance depth, as it gets closer to the critical coupling regime. Here, the resonance depth is increased by 0.1~dB only. The total loss added by nonlinear mechanisms is therefore negligible.

We can note that the waveforms representing $\phi_{\rm{FCD_{NL}}}(t)$ and $a_{\rm{FCA_{NL}}}(t)$ have the same pattern, since they directly describe the carrier dynamics. Their amplitudes vary on the same time scale as the modulation signal, conditioned by $\gamma_N$. In comparison, the carrier concentration $\Delta N(t)$ is represented in Fig.~\ref{fig:sim_transient}(e) and shows the common pattern. The calculated temperature change is shown in Fig.~\ref{fig:sim_transient}(f), where a local heating of about 28~degrees is observed inside the cavity and the amplitude of its variations is negligible. The temperature dynamics pattern directly describes $\phi_{\rm{th}}(t)$. Other comparable waveforms are the ones describing $\phi_K(t)$ and $a_{\rm{TPA}}(t)$ that actually translate the optical dynamics of the cavity since these terms directly depend on the intracavity energy $U(t)$, also shown in Fig.~\ref{fig:sim_transient}(g). These dynamics are governed by the decay time of the electric field due to loss and coupling, as well as the memory effect due to the propagation over several round-trips, which implies a certain time for the energy to stabilize after a transition, thus showing overshoots and undershoots. The output power, shown in Fig.~\ref{fig:sim_transient}(h), sees the dynamics of both round-trip phase and attenuation terms.

\subsection{Static transmission through wavelength sweeping}\label{subsection:wlsweep}

\begin{figure}[t]
    \centering
    \includegraphics[width=1\linewidth]{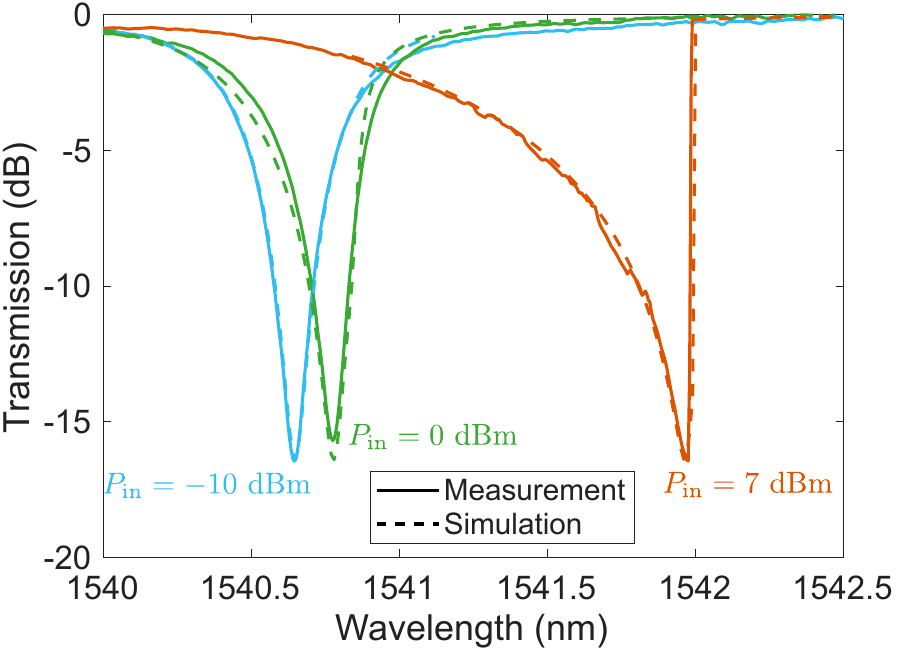}
    \caption{Measured and simulated transmissions by wavelength sweeping for input powers of $-10$~dBm, 0~dBm and 7~dBm.}
    \label{fig:sim_mes_trans}
\end{figure}

The static power transmission can be calculated the same way as done experimentally by wavelength sweeping. To do so, the wavelength detuning $\delta\lambda$ is swept in the simulation. For each tested detuning, the values of $\Delta T$ and $\Delta N$ obtained from the previous tested detuning are used as initialization. Therefore the round-trip phase shift and attenuation induced at the previous detuning are kept and the resulting measured transmission shows a resonance that looks asymmetric. This artifact can be observed in the simulated and measured transmissions shown in Fig.~\ref{fig:sim_mes_trans}, with input powers of $-10$~dBm, 0~dBm and 7~dBm. The static transmission measurements were performed using the setup described in appendix~\ref{appendix:device}, with a sweeping wavelength source. We can notice that the resonance becomes more asymmetric as the input optical power increases. This asymmetry describes a red shift of the resonance, as the power coupled into the cavity increases when the source wavelength gets closer to the resonance wavelength during the sweep. Once the source wavelength corresponds to the resonance wavelength, no more power can be coupled and the energy in the cavity is released when the source wavelength passes the resonance wavelength. Then, the resonance is rapidly blue-shifted towards another stable state, which is translated by the transmission jump seen on the measurement. Such behavior describes the well known thermal bistability existing in optical microcavities~\cite{Carmon2004,Priem2005,Xu2006,Johnson2006,deCea2019}. The resonance red shift and asymmetry is clearly observed and quantitatively agrees with the measured transmissions. Since the resonance is shifting depending on the tested detuning value, we have to redefine what we call the wavelength detuning. What we note $\delta\lambda$ is the tested detuning in the simulation, which corresponds to the difference between the source wavelength and the resonance wavelength at the bias voltage, in absence of modulation and with no additional induced shift. In the following, we call this detuning the relative detuning, as it is relative to the non-shifted resonance. We also introduce what we call the absolute detuning, which corresponds to the real detuning when the resonance has been shifted due to the physical mechanisms involved. We explain in section~\ref{subsection:nlimpact} how to measure it.

\begin{figure}
    \centering
    \includegraphics[width=0.95\linewidth]{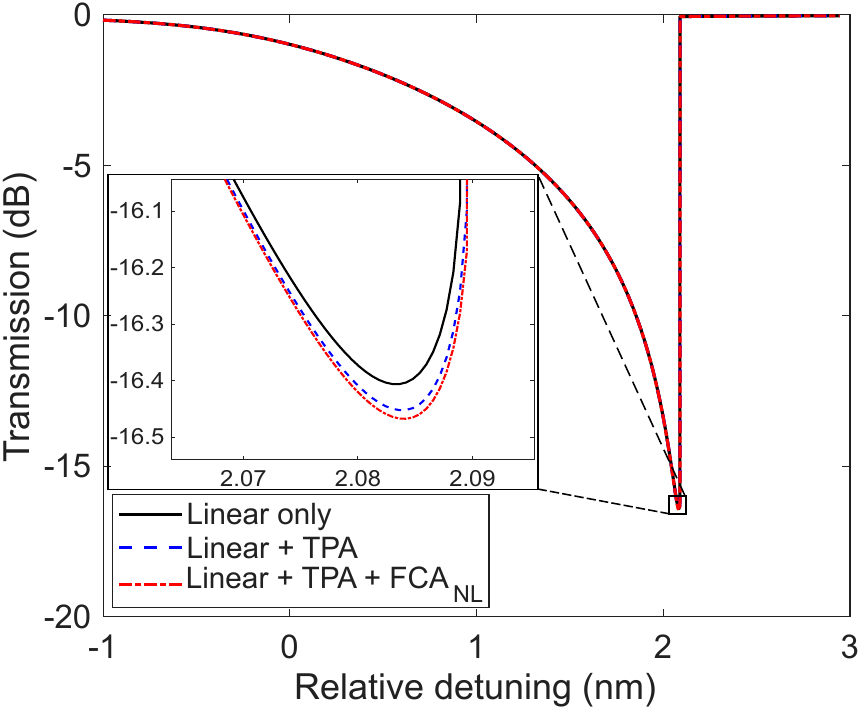}
    \caption{Simulated static transmission at 10~dBm of input power by wavelength sweeping considering the thermal phase shift only. Absorption contributions are explored, with linear propagation loss only, linear and \ac{TPA} and linear, \ac{TPA} and nonlinear \ac{FCA}.}
    \label{fig:wlsweep_l_nl}
\end{figure}

We can compare which mechanisms mainly contribute to the resonance wavelength shifting. Since wavelength sweeping is practically slow compared to the modulation speed, we can consider the steady state condition, such as $\frac{\dif \Delta T(t)}{\dif t}=0$ and $\frac{\dif \Delta N(t)}{\dif t}=0$. Then, \eqref{eq:dDTdt} and \eqref{eq:dNdt} are simplified and directly give $\Delta T(t)$ and $\Delta N(t)$. We can focus on the mechanisms influencing the thermal phase shift as the transient response study already showed that this term is the main contributor to the resonance wavelength shift. According to \eqref{eq:dDTdt}, \eqref{eq:P_A} and \eqref{eq:phi_th}, the thermal phase shift $\phi_{\rm{th}}$ is proportional to the absorbed power $P_A$, which includes a linear contribution through $\gamma_{\rm{L}}U$ and a nonlinear contribution through $\left(\gamma_{\rm{TPA}}+\gamma_{\rm{FCA_{NL}}}\right)U$, that can be calculated separately. Fig.~\ref{fig:wlsweep_l_nl} shows the static transmission simulated by wavelength sweeping at 10~dBm of input power considering only the thermal phase shift in the steady state condition and including the different contributions in the absorbed power. We can observe that the nonlinear contribution from \ac{TPA} and \ac{FCA} is actually negligible, as it shifts the resonance by about 1~pm only. Consequently, the observed resonance wavelength shift essentially results from the absorbed power through linear propagation.

\subsection{Experimental validation: impact of nonlinear mechanisms on the modulation performance}\label{subsection:nlimpact}

The impact of the nonlinear mechanisms on the modulation dynamics can be experimentally highlighted by several methods. Previously, we calculated the quantity of added intracavity loss due to \ac{TPA} and \ac{FCA}. If these quantities were not negligible, we should observe different decay times depending on the optical input power, leading to different Q-factors and resonance depths. To confirm the observations made with the model, we expect to see no measurable change of Q-factor under different input optical powers. Usually, the Q-factor of an \ac{MRM} can easily be extracted from static transfer function measurements by measuring the \ac{FWHM} of the Lorentzian transmission spectrum. However, it is not that straightforward to extract it under high optical power, as we saw that the \ac{MRM} is heating during the wavelength sweep of the \ac{TLS} when the source wavelength is approaching the resonance, which leads to asymmetric measured transmission spectra. The \ac{FWHM} cannot be extracted in this case. To solve this problem, we propose to extract it using the experimental setup described in appendix~\ref{appendix:Q_EO_messetup}. Its principle is to use a white noise source at the input and measure the optical spectrum with an \ac{OSA} at the output, which allows measuring the \ac{MRM}'s transfer function such as a filter, without requiring a wavelength sweep with a single tone. A laser source is mixed with the white noise and is used as a probe in order to see how it changes the resonance properties depending on its power. Since no wavelength sweeping is done, we can directly observe the Lorentzian resonance when the offset thermal phase shift is already present, avoiding any measurement artifact. A similar technique was recently proposed in \cite{Gantz2026} to directly study the bistability of silicon \acp{MRM}.

\begin{figure*}
    \centering
    \includegraphics[width=1\linewidth]{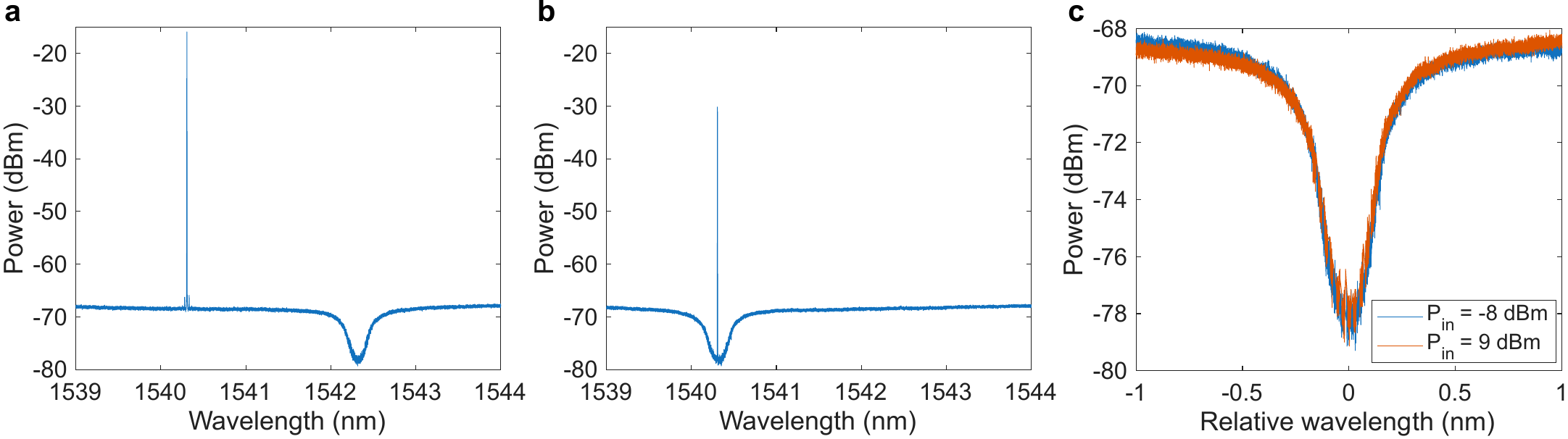}
    \caption{Measured spectra from the \ac{OSA} when the laser probe and the resonance are (a)~detuned and (b)~tuned. (c)~measured spectra at \ac{MRM} input powers of $-8$~dBm and 9~dBm and at near-zero detuning. The laser and its side modes have been digitally filtered out. The wavelength is relative since both resonance wavelengths are matched for comparison.}
    \label{fig:spectrum_QhighP}
\end{figure*}

Firstly, we focus on the spectrum measured by the \ac{OSA} in absence of modulation in order to measure the static transfer function of the \ac{MRM}. Fig.~\ref{fig:spectrum_QhighP}(a) and (b) show examples of the measured spectrum when the resonance-source detuning is relatively high and when the detuning is null. The detuning is controlled by biasing the \ac{MRM} using an integrated heater. In both measurements, the white noise is filtered by the \ac{MRM}, thus letting the resonance appear. The transfer function here is symmetric since no wavelength sweep is done with the \ac{TLS}. We can then measure the \ac{FWHM} under different input powers. Moreover, by identifying the source and resonance wavelengths, we are able to measure the absolute detuning in real time. Fig.~\ref{fig:spectrum_QhighP}(c) shows the measured spectra at input powers of $-8$~dBm and 9~dBm and at an absolute detuning of $-10$~pm, allowing to let a lot of energy stay in the cavity while being stable enough to not induce the resonance shift jump. For more clarity, the optical pump has been digitally removed, as well as the side modes of the \ac{TLS} that were also amplified by the \ac{EDFA} in the setup. We can observe that the resonance shape is unchanged between low and high input power. From these measurements, the same Q-factor of 3600 was extracted. This first experiment confirms that the nonlinear absorption is too low to induce a change in the optical bandwidth.

\begin{figure}
    \centering
    \includegraphics[width=0.9\linewidth]{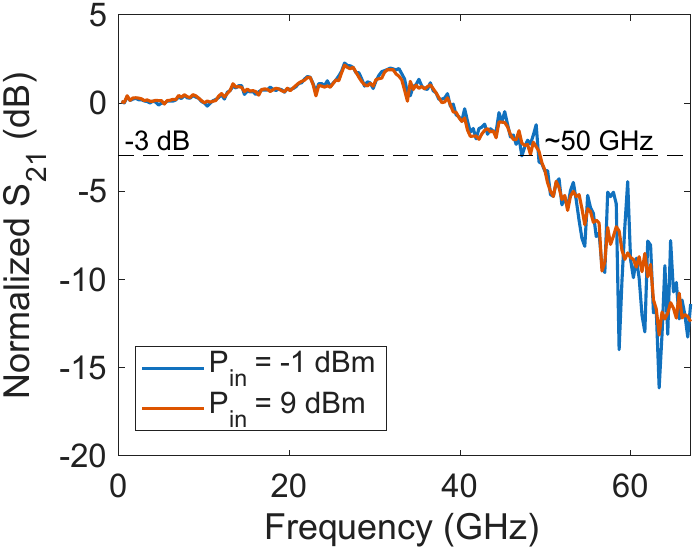}
    \caption{Measured electro-optic frequency responses for input powers of $-1$~dBm and 9~dBm, at an absolute detuning of $-150$~pm. The detuning value is ensured at each input power from the spectrum measurements and heater adjustment.}
    \label{fig:S21_mes}
\end{figure}

\begin{figure*}
    \centering
    \includegraphics[width=1\linewidth]{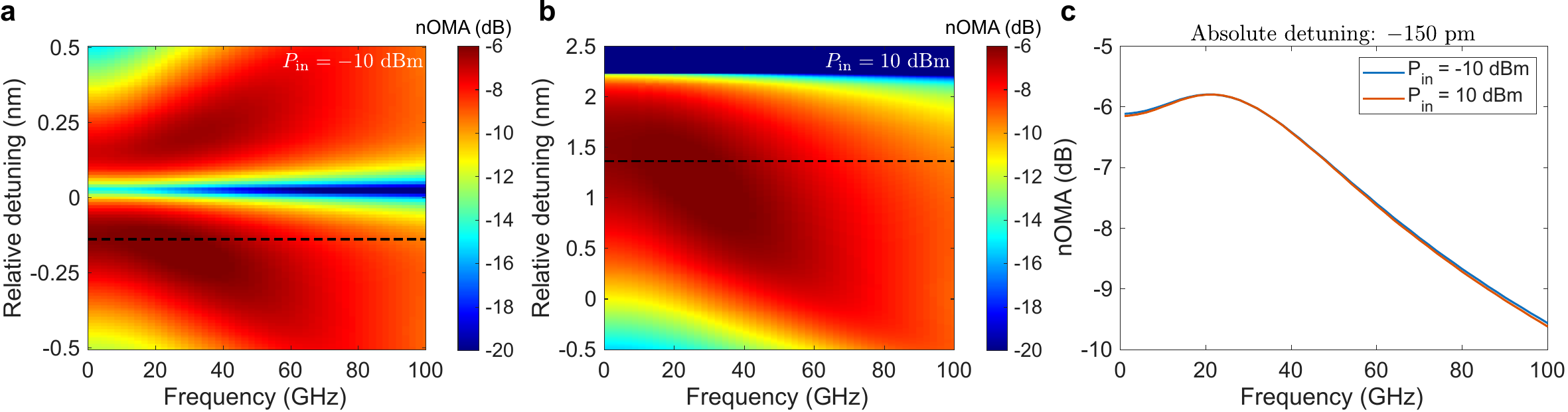}
    \caption{Simulated normalized \ac{OMA} (noted nOMA) as a function of the modulation frequency and the relative detuning for input powers of (a)~$-10$~dBm and (b)~10~dBm, where the dashed line designates the absolute detuning of $-150$~pm. (c)~Normalized \ac{OMA} as a function of the modulation frequency at the absolute detuning of $-150$~pm.}
    \label{fig:sim_OMA_freq_det_Pin}
\end{figure*}

Secondly, we measured the electro-optic bandwidth with a \ac{VNA}. This time, an absolute detuning of $-150$~pm and a minimum input power of $-1$~dBm were chosen in order to be able to retrieve the modulated wave above the noise floor. Fig.~\ref{fig:S21_mes} represents the measured frequency response at input powers of $-1$~dBm and 9~dBm. A 3-dB electro-optic bandwidth of about 50~GHz is measured in both cases. More importantly, identical electro-optic responses are obtained. The increased bandwidth results from an optical peaking enhancement conditioned by the detuning, which defines the trade-off between \ac{OMA} and bandwidth~\cite{Mueller2014,Yu2014}. This trade-off remains unchanged in our measurements between $-1$~dBm and 9~dBm, which confirms that the decay time is not changed when using different input optical powers. Therefore, these results suggest that the bandwidth enhancement previously reported at high optical power~\cite{Chen2023,Shateri2024}, can be explained by a thermally induced change of the operating detuning, such as an additional bias, rather than by a nonlinear modification of the \ac{MRM} dynamics. However, concerning the fundamental characteristics of the \ac{MRM}, no significant Q-factor change is actually induced.

Hence, if we pay attention to the absolute detuning, or the \ac{IL} operation point, similar modulation performance should be observed, since the trade-off between \ac{OMA} and bandwidth remains unchanged. This behavior was also predicted by our model, as shown in Fig.~\ref{fig:sim_OMA_freq_det_Pin}(a) and (b) representing the calculated normalized \ac{OMA} (normalized to the input power) as a function of the modulation frequency and the relative detuning for input powers of $-10$~dBm and 10~dBm, respectively. We can note that at $-10$~dBm, the \ac{OMA} local minimum supposed to be found at zero detuning is already slightly shifted in wavelength, indicating a slight temperature increase (calculated to reach up to $\sim 0.3$~K inducing a resonance shift up to $\sim 22$~pm) even at such a low input power. The asymmetry of \ac{OMA} relatively to the resonance wavelength comes from the loss modulation present in silicon, which implies a modulation of the \ac{MRM}'s resonance depth in a quantity that depends on whether the coupling regime is close to critical. In over-coupled \acp{MRM}, this loss modulation, combined to phase modulation, leads to a higher \ac{OMA} at negative detunings. The heat maps show that the \ac{OMA} stays in the same range ($-20$ to $-6$~dB) for different input powers and that the optical peaking enhancement is present at the same frequencies. On the wavelength dimension, the \ac{OMA} appears to vary over a wider wavelength range as the input power increases. This actually translates the resonance shifting during the source wavelength sweep, in the same way the resonance from the static transfer function appears wider at high power on Fig.~\ref{fig:sim_mes_trans}. However, if we compare the calculated \ac{OMA} at a common absolute detuning, the same values are obtained under different input powers. To see it, an example of the \ac{OMA} as a function of the modulation frequency was taken at the common absolute detuning of $-150$~pm (calculated from the induced thermal phase shift $\langle\phi_{\rm{th}}(t)\rangle$) and represented in Fig.~\ref{fig:sim_OMA_freq_det_Pin}(c). The same response for the two different tested input powers is indeed observed, then indicating no difference of normalized \ac{OMA} at the same absolute detuning and then no change of \ac{OMA}-bandwidth trade-off between different input powers.

\begin{figure*}
    \centering
    \includegraphics[width=1\linewidth]{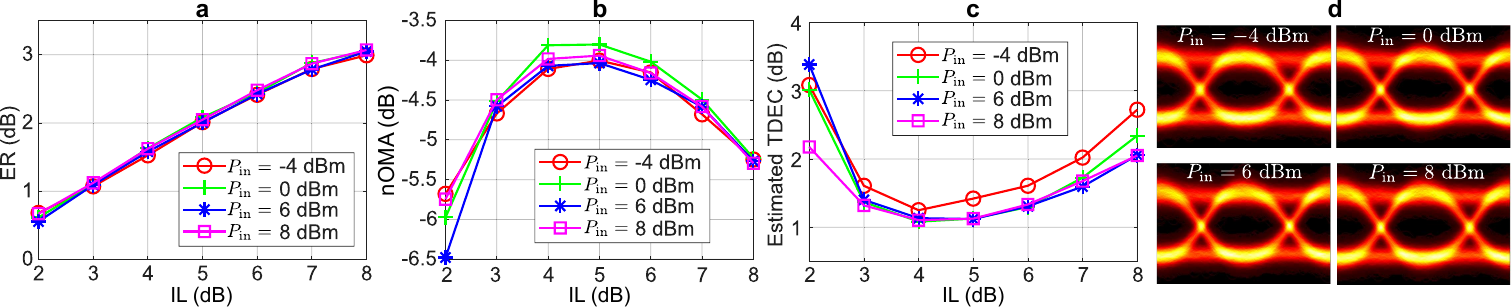}
    \caption{Data transmission measurements for different input powers at different \ac{IL} operation points. (a)~\ac{ER}; (b)~normalized \ac{OMA}; (c)~estimated \ac{TDEC}; (d)~eye diagrams at an \ac{IL} of 5~dB.}
    \label{fig:transmission_results}
\end{figure*}

As additional support, we performed data transmission at different input powers to evaluate any possible performance change. In order to study the performance on a wide detuning range, we used an over-coupled O-band \ac{MRM} with grating couplers allowing less fiber-chip \ac{IL}. Its Q-factor is about 7260 and it uses a smaller waveguide width of 410~nm. Radius and doping profile remain similar to the C-band device. and The corresponding setup is presented in appendix~\ref{appendix:transmission_setup}. Since no high-resolution O-band \ac{OSA} was available for detuning measurement, we compared the performance at different \ac{IL} operation points, indirectly translating an absolute detuning. \ac{NRZ} modulation at 51.2~Gb/s is performed and metrics such as \ac{ER}, \ac{OMA} and \ac{TDEC} are extracted at different \ac{IL} operation points and for input powers of $-4$~dBm, 0~dBm, 6~dBm and 8~dBm. The reference receiver for \ac{TDEC} estimation is based on the specification given by the \ac{OCI-MSA}~\cite{Amiralizadeh2026}: a fourth-order Bessel-Thomson filter with 25.6~GHz bandwidth, a target \ac{BER} of $2.4\times 10^{-4}$, no equalization is applied, and the histograms are taken at 0.4 and 0.6 unit intervals. Fig.~\ref{fig:transmission_results}(a)-(c) represent the measured \ac{ER}, \ac{OMA} that is normalized because of amplification in the receiver, and estimated \ac{TDEC}, respectively, as a function of the \ac{IL} operation point. Fig.~\ref{fig:transmission_results}(d) shows the corresponding eye diagrams at an \ac{IL} of 5~dB. As expected from the model, the \ac{ER} remains unchanged when varying the input power, for any \ac{IL} operation point. The optimal \ac{OMA} is obtained at an \ac{IL} of 5~dB but the optimal \ac{TDEC} is obtained at 4~dB, also for each tested input power. The optimal \ac{IL} between \ac{OMA} and \ac{TDEC} is different because \ac{TDEC} translates the eye closure that is also conditioned by \ac{ISI} that is influenced by the electro-optic bandwidth. Then, the \ac{TDEC} describes the whole trade-off between \ac{OMA} and bandwidth. We observe that this trade-off is kept no matter the input power used, which is consistent with a negligible Q-factor change.

\section{Discussion}\label{section:discussion}

\subsection{Impact of nonlinear mechanisms on longer modulation time scales}

\begin{figure}
    \centering
    \includegraphics[width=1\linewidth]{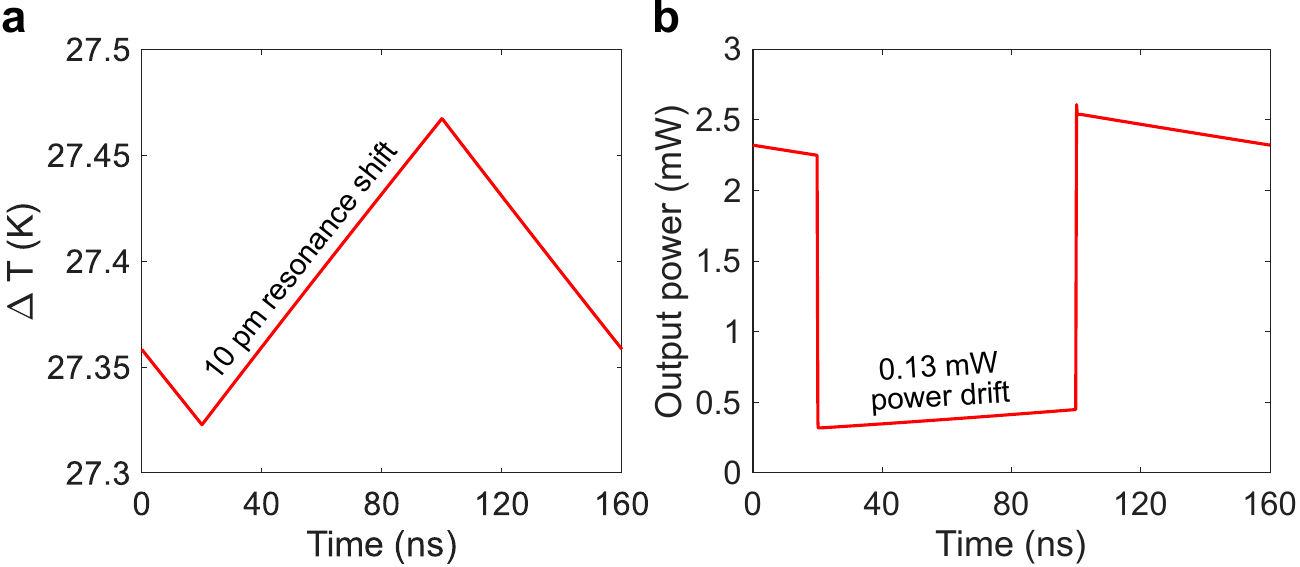}
    \caption{Simulated modulation with a signal containing two transitions spaced by 80~ns. (a)~Temperature variation in the \ac{MRM} and (b)~output power.}
    \label{fig:sim_longseq}
\end{figure}

We showed that silicon \acp{MRM} designed for high-speed operation do not suffer from performance impairment due optical nonlinear mechanisms, as their impact is negligible on the modulation dynamics. The only observable effect is the temperature change, that can be considered as a constant change in time domain (additional heating bias) because of its slow dynamics. However, it is important to note that such an effect could be observed at much longer time scales. It is the case for example in \cite{deCea2019} where performance impairment due to optical nonlinear mechanisms was shown on the modulated signal at a symbol rate of 0.5~Gbaud. This study was also conducted with a signal containing a few bits only. In high-speed modulation, we might still see an impact of the temperature dynamics when a long sequence of same bits is transmitted. Since such a long sequence would be hard to compute and even to experimentally reproduce because of lack of memory, we can nevertheless estimate the impact since we know the temperature decay rate. We simulated two transitions happening 80~ns apart from each other in the same conditions of the simulation in section~\ref{subsection:transientresp}, at an input power of 10~dBm, an \ac{IL} operation point of 10~dB and with a voltage amplitude of 3~V$_{\rm{pp}}$. The calculated temperature shift is shown in Fig.~\ref{fig:sim_longseq}(a). The corresponding output power representing the optical signal is represented in Fig.~\ref{fig:sim_longseq}(b). In the 80~ns time period of the stabilized signal state, the temperature increases approximately linearly by 0.14~K. This corresponds to a resonance shift of about 10~pm. This resonance shift is high enough to induce a noticeable output power drift on the calculated waveform in Fig.~\ref{fig:sim_longseq}(b). As described in \cite{deCea2019}, this can induce power penalty during transmission, translating an eye diagram closure, especially if the \ac{MRM} is designed with a low bandwidth or if the optical signal-to-noise ratio is not high enough. Nevertheless this simulated signal represents a symbol rate of 12.5~Mbaud. By extrapolating this observation to high speed such as 100~Gbaud, this indicates that at a sequence of at least 8000 identical bits of the same value would be necessary to observe the same effect, or at least 800~bits if we use intermediate rates of at least 10~Gbaud. Although the thermal response is slow compared with individual symbols in high-speed operation, it can respond to longer-term changes in average intracavity power. The negligible thermal variation over short modulation intervals should therefore be distinguished from possible pattern-dependent drift over longer time scales.

\subsection{Impact of nonlinear mechanisms with higher powers and Q-factors: a design space for power handling}

In another configuration, a higher Q-factor would allow to store more energy in the cavity, which would increase the loss induced by \ac{TPA}. As an example, we simulated an over-coupled microring with a Q-factor of about 20000 with a resonance depth of 14~dB, considering no modulation. The linear round-trip attenuation $a_0$ in this case is equal to 0.99, and the total round-trip attenuation $a$ that includes both linear and nonlinear terms is equal to 0.9895. The added loss is mainly due to the \ac{TPA} contribution and represents this time 0.004~dB over the ring circumference. This seems quite negligible, but at this scale, with a higher Q-factor and in a coupling regime close to critical, the resonance depth is still increased by 1~dB, which could potentially lead to a change in \ac{ER}, or at least, a different \ac{OMA}-bandwidth trade-off.

\begin{figure}
    \centering
    \includegraphics[width=1\linewidth]{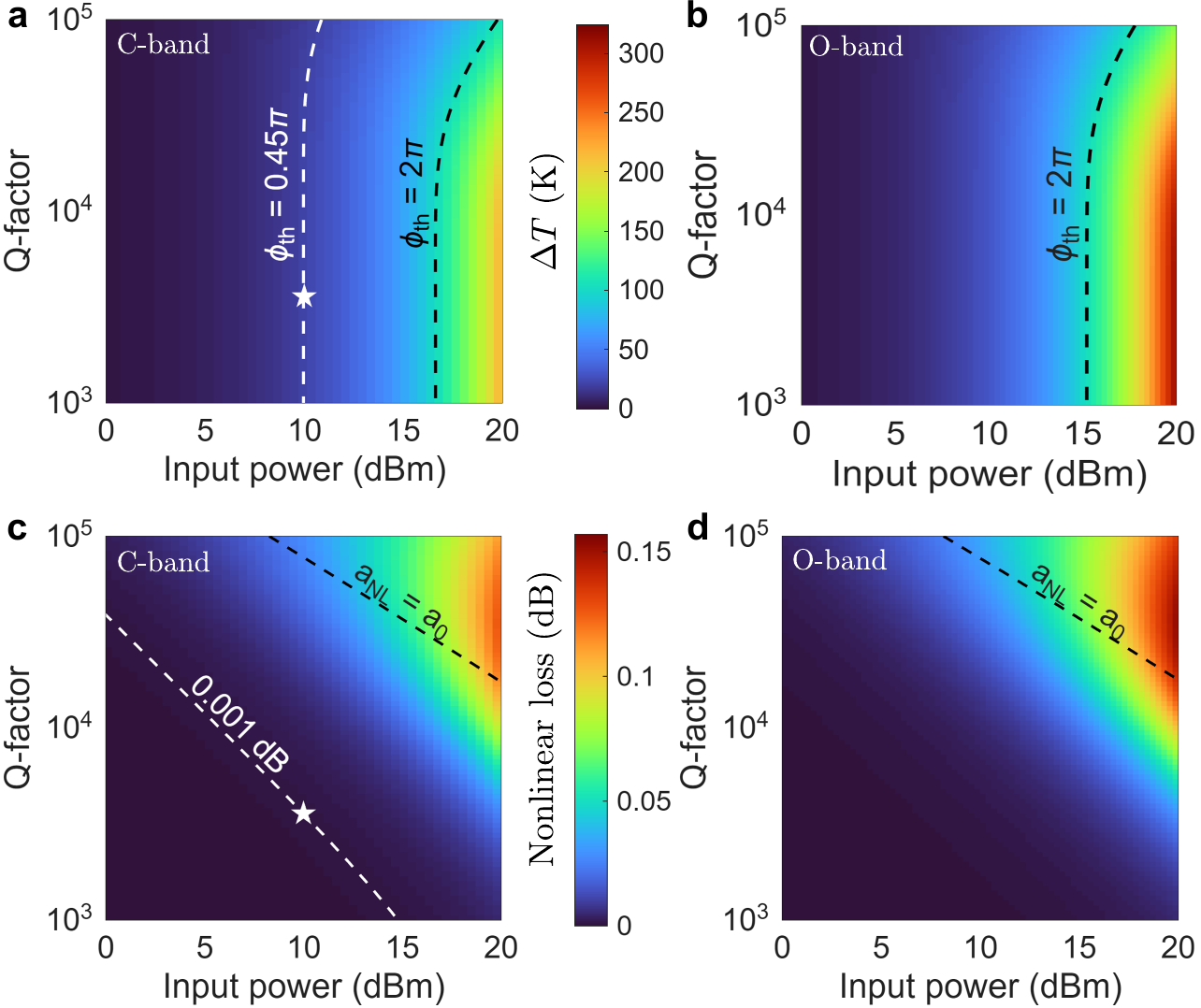}
    \caption{Design space considering thermal phase shift in (a)~C-band and (b)~O-band; and the nonlinear round-trip loss in (c)~C-band and (d)~O-band; as a function of input power and Q-factor under critical coupling regime. Here, $a_{\rm{NL}} = a_{\rm{TPA}}a_{\rm{FCA_{NL}}}$.}
    \label{fig:designspace}
\end{figure}

We can generalize the study to any Q-factor and input power in order to understand how much the nonlinearities impact the phase shift and the added loss for a design purpose. To quantify the nonlinearities, we can consider no modulation, which simplifies \eqref{eq:dDTdt} and \eqref{eq:dNdt} to have steady-state solutions that can be calculated quickly. Fig.~\ref{fig:designspace} shows the calculated thermal phase shift and nonlinear loss for different input powers and loaded Q-factors, considering the physical parameters valid in C-band and including an extension to O-band. The O-band design assumes a smaller waveguide width of 410~nm, as demonstrated in the device used for data transmission in section~\ref{subsection:nlimpact}. Zero detuning is kept in order to represent the case with the maximum stored energy, and critical coupling is ensured in the linear regime ($a_{\rm{FCA_L}}=\sigma$) in order to represent a reference Q-factor (considering most designs are expected to reach a high resonance depth for an acceptable \ac{ER} hence being slightly over-coupled or slightly under-coupled). Figs.~\ref{fig:designspace}(a)-(b) show that the resonance is thermally shifted with the same quantity as a function of the input power for different Q-factors until a certain value where the shift becomes actually smaller. This behavior can be counterintuitive since more energy should be stored as the Q-factor is increased. However, the added nonlinear loss becomes high enough to unbalance the total round-trip loss with the coupling strength, hence exiting the critical coupling condition and finally leading to less stored energy. Figs.~\ref{fig:designspace}(c)-(d) show the corresponding added nonlinear loss that becomes significant under certain conditions (see the dashed black line representing the threshold where the added nonlinear round-trip loss equals the linear round-trip loss). We can note that the thermal phase shift can reach $2\pi$ at around 17~dBm for the C-band design and 15~dBm for the O-band design (when the nonlinear loss is still negligible to change the coupling regime), which corresponds to a resonance shift of a full \ac{FSR}. The white star marks the loaded Q-factor and input power for the studied \ac{MRM} as comparison in terms of order of magnitude. The design space is evaluated at critical coupling, which maximizes the absorbed power and hence the thermal phase shift at a given Q-factor. The studied device is slightly over-coupled and reaches 98\% of the critically-coupled phase shift, with a 14\% larger nonlinear loss. From this input power value, nonlinear absorption can potentially start to not be negligible anymore, as suggested in~\cite{Gantz2026}. However, this power threshold is highly dependent on the waveguide design and operating band. For example, O-band waveguides typically need a smaller width than in C-band to ensure single-mode operation, hence reducing the ring volume and increasing the absorbed power from \ac{TPA} according to \eqref{eq:gamma_TPA}, and increasing the temperature variation according to \eqref{eq:dDTdt}. Moreover, the \ac{TPA} coefficient $\beta$ is about 1.4 times higher in O-band, according to the data provided in \cite{Bristow2007}, then enhancing the nonlinear absorption in O-band. Figs.~\ref{fig:designspace}(b) and (d) show that for the O-band design, the effective volumes calculated according to a waveguide width of 410~nm are reduced, thus making the temperature variation and the \ac{TPA} higher in this device for a similar input power. However, such a case would rarely represent a practical implementation, since such a high input power could be reached only if other sources of loss (e.g. fiber-chip \ac{IL}, routing and additional couplers in a full circuit) are negligible.

\subsection{Bistability study for resonance bias control and stabilization}

This study points out the necessity to control the bias operation point. A heater is needed to finely tune the detuning in order to find the optimal \ac{OMA}-bandwidth trade-off for the best performance. Using thermo-optical heaters to achieve this biasing is a good solution in terms of tuning efficiency but has the cost of relatively high power consumption, as the half-wave power of such heaters is typically around 20-50~mW~\cite{Dong2010,Parra2024,Geravand2026}. Many works showed the possibility of getting rid of such components by permanently trimming the \ac{MRM} in post-fabrication~\cite{Bachman2013,Bachman2017,Jayatilleka2021,Zhang2024,Xu2025,Wu2025,Berube2026,Weckenmann2026_ECOC,Lefebvre2026}. These techniques constitute an active research field that could bring solutions to save a significant amount of energy for bias-less operation, as well as limiting the required design redundancy due to fabrication variation. However, these trimming techniques do not cancel the resonance shift due to local temperature change. Then, such a model should be taken into account in this kind of process in order to properly change the physical properties of silicon \acp{MRM} for high-volume scale production. Another challenge brought by the nonlinear mechanisms is the known instability when approaching the resonance. We saw that under high power, it is impossible to choose an operation point at a positive detuning since the resonance gets abruptly blue-shifted after the source wavelength reaches the resonance wavelength. This results in a fast resonance shift, translated by the jump observed in the static transfer functions. Depending on the application (either operate at an optimal non-zero detuning for \ac{IM-DD} or operate at zero detuning for coherent modulation~\cite{Geravand2025}), different stabilization methods based on heater correction might be used~\cite{Wang2022,Zanetto2023,Geravand2026,Musat2026,Shi2026}. If the resonance shift can be precisely predicted thanks to the implemented model, these stabilization methods could eventually be improved.

\begin{figure}
    \centering
    \includegraphics[width=1\linewidth]{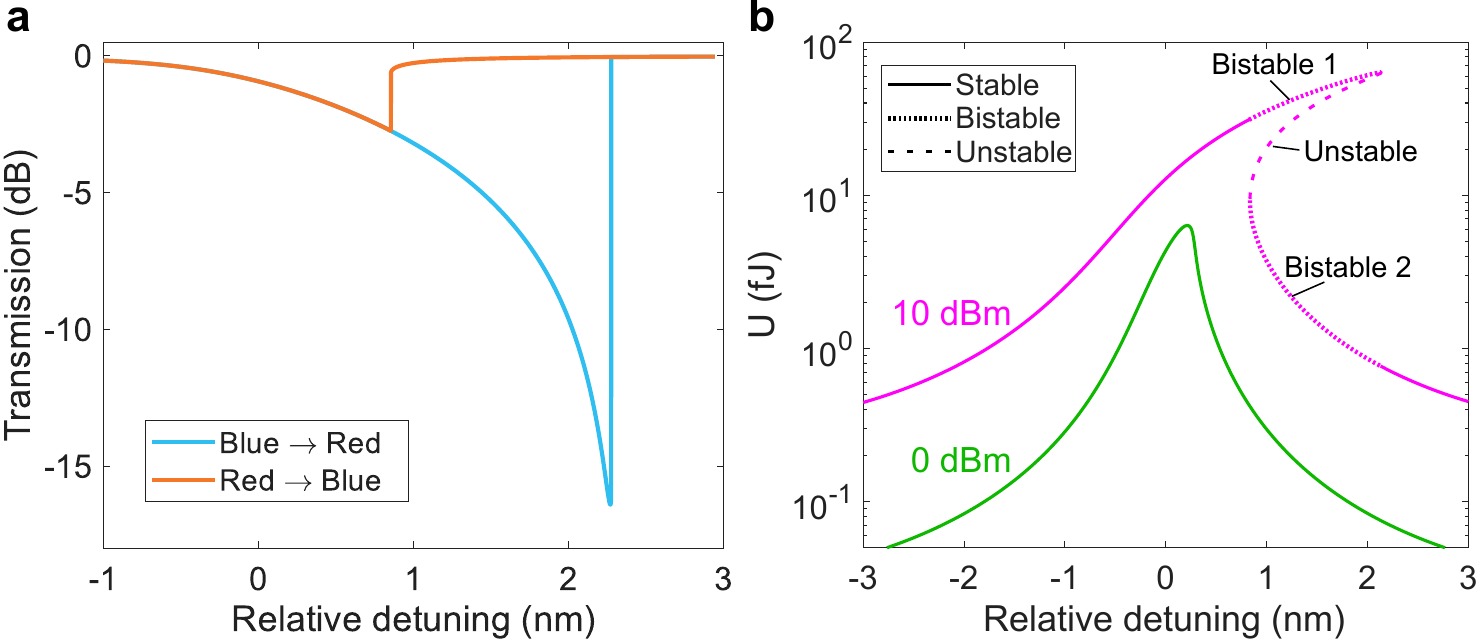}
    \caption{\ac{MRM} bistability shown by the model with (a)~static transmission exhibiting two resonances from wavelength sweeping in both directions at an input power of 10~dBm and (b)~intracavity energy as a function of the relative detuning for different input powers, with different stability states.}
    \label{fig:bistability}
\end{figure}

Predicting the bistable resonance hysteresis is also crucial in order to integrate an efficient stabilization mechanism. As a continuity of the simulated transmission of our high-speed \ac{MRM} in section~\ref{subsection:wlsweep}, we simulated a sweep from blue to red wavelengths, then from red to blue wavelengths, for an input power of 10~dBm, which led to the transmissions depicted in Fig.~\ref{fig:bistability}(a). We can observe the two possible resonance wavelengths translating the bistability. An important feature of the red-to-blue wavelength sweep is the reduced observable resonance depth. In this sweep direction, the source approaches the resonance from its red side, while the thermally induced red shift moves the resonance toward the source. As the detuning decreases, the absorbed power and hence the temperature increase, which further reduces the detuning. This positive feedback remains limited as long as the ring stays on the cold branch, where the transmission is close to 0~dB. At a relative detuning of about 0.85~nm, the cold branch ends: the heating can no longer be balanced by the thermal dissipation, and the ring switches abruptly to the hot branch. During this transition, the resonance shifts past the source wavelength, so that the source ends up on the blue flank of the hot resonance and the transmission drops abruptly to about $-2.8$~dB. As the sweep continues toward shorter wavelengths, the source moves away from the hot resonance, which cools and relaxes back. Consequently, the source never coincides with the resonance center in this sweep direction, and the full resonance extinction is not observed. Fig.~\ref{fig:bistability}(b) shows the corresponding intracavity energy representing the stability space given for different input powers, which can be used to map all the possible stable states and see at which input powers the system is bistable. The unstable branch translates the unavailable resonance depth when approaching the source from the red side toward blue wavelengths. Heating pulls the resonance toward the laser faster than the ring can cool, and any perturbation drives the ring to one of the outer stable branches. Because \ac{FCD} is about three orders of magnitude weaker than the thermo-optic phase shift, no oscillatory (self-pulsing) instability is expected, and this criterion is sufficient. Bistability appears at the lowest input power for which three steady states coexist at some detuning. For the studied \ac{MRM}, it appears at about 2.1~dBm. Such power threshold can be obtained analytically using the method described in appendix~\ref{appendix:stability}, which also shows that the first bistability occurs at a relative detuning (relative to the cold resonance) of $\sqrt{3}$ times the half width at half maximum of the static transmission on the red side.

Accordingly, the blue side of the resonance is preferable for efficient operation, even if the available voltage range of the heater is high enough to cover the hysteresis range. An initialization of the heater bias has to be ensured to have a detuning on the blue side, then the optimal detuning can be reached with a progressive voltage adjustment. In terms of design for \ac{IM-DD} transmission, it is therefore highly recommended to design an over-coupled \ac{MRM} in order to maximize the \ac{ER} on the blue side of the resonance, which is slightly higher due to the loss modulation through \ac{FCA}. Consequently, a reliable stabilization mechanism should be designed once the bistability range for a specific design and the operating power are properly defined.

\vspace{-0.1cm}
\section{Conclusion}\label{section:conclusion}

We developed and experimentally validated a dynamic model describing silicon \acp{MRM} operating under high optical input powers. By combining a round-trip field formulation with self-consistent treatments of \ac{TPA}, \ac{FCA}, \ac{FCD}, and Kerr nonlinearity, the model captures the coupled temperature, carrier, and cavity dynamics that govern the device behavior. The simulated wavelength sweeps accurately reproduce the resonance asymmetry observed experimentally at high optical powers. The steady-state study of linear and nonlinear contributions in the absorbed power showed that the thermal phase shift, typically present under high input power, essentially results from the linear propagation absorption. Analysis of the nonlinear mechanisms shows that, for high-speed silicon \acp{MRM} with Q-factors typically on the order of $10^3$, their impact on modulation dynamics is actually negligible. The additional losses induced by nonlinear absorption contributions are insufficient to significantly modify the cavity decay time, resulting in no measurable variation of resonance depth and optical bandwidth. Experimental measurements confirm identical Q-factor, electro-optic response and \ac{OMA}-bandwidth trade-off at different input powers when the absolute detuning is maintained. These results show that the bandwidth enhancement previously reported at high optical powers originates from an increased peaking enhancement coming from a thermally induced resonance shift. This thermal phase shift modifies the operating detuning point such as an additional bias, but does not influence the intrinsic cavity dynamics. Consequently, the fundamental \ac{OMA}-bandwidth trade-off remains unchanged.
Beyond the studied device, the validated model was used to explore a broader design space spanning optical input power, Q-factor and operating detuning. This analysis identifies the regimes where both linear and nonlinear effects influence resonance biasing through bistability and power handling, providing practical guidance for the design and operation of silicon \acp{MRM} under high optical powers. This work provides a more comprehensive understanding of silicon \ac{MRM} nonlinear dynamics and offers a valuable predictive tool for their design, optimization, and stabilization across a wide range of applications where modulation and optical nonlinearities coexist.

\begin{appendices}
\section{Device design and characterization}\label{appendix:device}

\begin{figure}[t]
    \centering
    \includegraphics[width=0.5\linewidth]{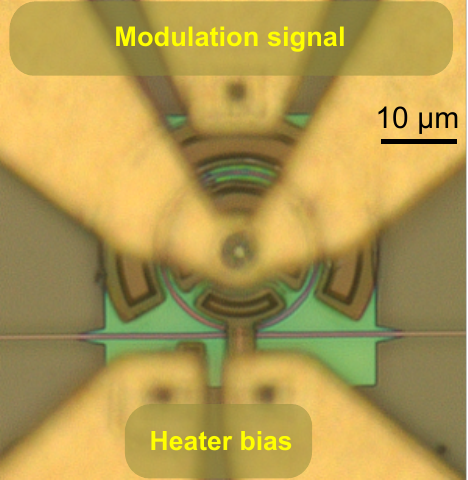}
    \caption{Photograph of the studied MRM.}
    \label{fig:MRM_photo}
\end{figure}

An all-pass silicon \ac{MRM} is used as experimental reference and is shown in Fig.~\ref{fig:MRM_photo}. The \ac{MRM} was fabricated on the Advanced Micro Foundry 220~nm-thick \ac{SOI} platform. It was designed for C-band with a waveguide width of 500~nm. The cavity is intermediately doped, forming a p-n junction designed to operate in the depletion regime for high-speed modulation with a resonance-shift efficiency of 22~pm/V. The gap between the cavity and the bus waveguide is chosen in order to operate close to the critical coupling regime, giving a high resonance depth of 16~dB, for a Q-factor of about 3600. An n-doped resistive layer is also added to be used as \ac{DC} bias heater in order to finely tune the wavelength detuning between the resonance and the laser source.

\begin{figure}
    \centering
    \includegraphics[width=0.7\linewidth]{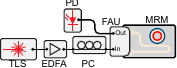}
    \caption{Experimental setup for static transfer function measurement.}
    \label{fig:staticTF_setup_mes}
\end{figure}

The resonance depth and Q-factor were retrieved from the power transmission function, measured by wavelength sweeping using a \ac{CW} \ac{TLS}. The corresponding experimental setup is shown in Fig.~\ref{fig:staticTF_setup_mes}. An \ac{EDFA} is used to reach up to 14~dBm at the input of the chip. A \ac{PC} is added just before the chip to couple the light into the \ac{TE} polarization. At the output of the chip, a \ac{PD} measures the optical power. The on-chip \ac{MRM} is connected to grating couplers at its input and output and the coupling is made by using a \ac{FAU}, giving an \ac{IL} of 7~dB per facet.

\section{Experimental setup for Q-factor and electro-optic frequency response measurements}\label{appendix:Q_EO_messetup}

\begin{figure}
    \centering
    \includegraphics[width=0.9\linewidth]{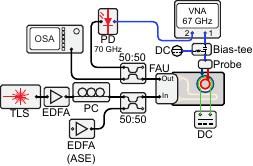}
    \caption{Experimental setup for the measurement of the Q-factor and the electro-optic response under high input optical power.}
    \label{fig:QhighP_setup}
\end{figure}

The experimental setup is depicted in Fig.~\ref{fig:QhighP_setup}. We use a \ac{TLS} and an \ac{EDFA} as a pump to be able to reach up to 9~dBm at the input of the \ac{MRM}. With this source we add, thanks to a 3-dB coupler, a white noise source by using the \ac{ASE} generated from a second \ac{EDFA}. At the output of the chip, we measure the optical spectrum with an \ac{OSA} with 100~MHz resolution. Note that 50~\% of the output power is sent to the \ac{OSA} and the other 50~\% is sent to a 70-GHz \ac{PD} connected to a 67-GHz \ac{VNA} for electro-optic frequency response measurement. A \ac{DC} voltage is applied to the \ac{MRM} heater in order to precisely control the detuning between the source and the resonance. A reverse \ac{DC} bias of 2~V is also applied on the \ac{MRM} p-n junction for carrier depletion operation, mixed with the \ac{RF} signal of the \ac{VNA} thanks to a bias-tee. The voltage signal is applied with a 67-GHz \ac{RF} probe. The frequency response of the \ac{RF} line is de-embedded to recover the frequency response of the modulator only.

\section{Experimental setup for data transmission}\label{appendix:transmission_setup}

\begin{figure}
    \centering
    \includegraphics[width=0.9\linewidth]{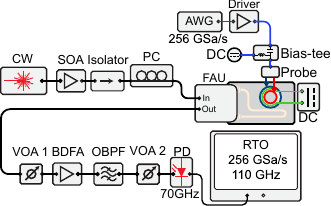}
    \caption{Experimental setup for data transmission.}
    \label{fig:transmission_setup}
\end{figure}

The experimental setup to perform data transmission on an O-band \ac{MRM} is shown in Fig.~\ref{fig:transmission_setup}. Compared to the setup presented in appendix~\ref{appendix:Q_EO_messetup}, the electrical source is replaced by a 256~GSa/s \ac{AWG} to generate an \ac{NRZ} signal at 51.2~Gb/s. The data is a \ac{PRBS} with a length of $2^{13}-1$ bits. No pulse shaping filter is applied. The voltage amplitude reaches 1.7~$\rm{V_{pp}}$ after using an \ac{RF} driver. The optical source is a \ac{CW} laser, amplified with a \ac{SOA}. An isolator avoids back-reflections from the fiber-chip interface towards the \ac{SOA} for better stability and a \ac{PC} aligns the polarization into the TE mode. On the receiver's side, amplification is performed by using a \ac{BDFA}, and an \ac{OBPF} suppresses the out-of-band \ac{ASE} noise. The first \ac{VOA} includes a monitoring \ac{PD} to measure the received power, allowing to know the \ac{IL} operation point of the \ac{MRM}. Using both \acp{VOA}, we ensure to keep the same \ac{OSNR} and average power at the high-speed \ac{PD} in order to compare the performance for different powers at the input of the \ac{MRM}. A 110-GHz bandwidth \ac{RTO} sampling at 256~GSa/s is used for the analog to digital conversion.

\section{Stability of the thermal steady states and bistability threshold}\label{appendix:stability}

This appendix derives the stability criterion of the steady states and the input power above which the \ac{MRM} becomes thermally bistable. The optical field builds up in a few photon lifetimes (picoseconds) and the free carriers follow within their lifetime, whereas the temperature responds on the thermal time scale (microsecond). On the thermal time scale, the field and the carriers can therefore be taken at their steady-state values for the instantaneous temperature, and the only dynamical variable is the temperature rise $\Delta T$ of the ring. From \eqref{eq:dDTdt}, factoring out $\gamma_{\rm th}$ gives
\begin{align}
\frac{\mathrm{d}\Delta T}{\mathrm{d}t} &= \gamma_{\rm th}\left[H(\Delta T) - \Delta T\right], \label{eq:app_dyn}\\
H(\Delta T) &= \Gamma_{\rm th} R_{\rm th}\, P_A(\Delta T), \label{eq:app_Hdef}\\
R_{\rm th} &= \frac{1}{\rho C V_R \gamma_{\rm th}} , \label{eq:app_Rth}
\end{align}
where $R_{\rm th}$ is the thermal resistance of the ring. The heating function $H(\Delta T)$ is the temperature rise that the absorbed power would sustain if the ring were held at $\Delta T$. It depends on $\Delta T$ because heating red-shifts the resonance by $\eta_T \Delta T$, with $\eta_T = (\lambda/n_g)\,\mathrm{d}n/\mathrm{d}T$, which changes the detuning seen by the laser and hence the stored energy and the absorbed power.
The steady states $\Delta T^*$ cancel the right-hand side of \eqref{eq:app_dyn}:
\begin{equation}
H(\Delta T^*) = \Delta T^* .
\label{eq:app_ss}
\end{equation}
Graphically, these correspond to the intersections of the heating curve $H(\Delta T)$ with the straight line of unit slope that represents cooling. To assess their stability, we write $\Delta T(t) = \Delta T^* + \delta T(t)$ with a small perturbation $\delta T$. Since $\Delta T^*$ is constant, $\mathrm{d}\Delta T/\mathrm{d}t = \mathrm{d}\,\delta T/\mathrm{d}t$, and a first-order Taylor expansion of the heating function gives
\begin{equation}
    H(\Delta T^* + \delta T) \approx H(\Delta T^*) + H'(\Delta T^*)\,\delta T,
    \label{eq:H_Taylor}
\end{equation}
where $H' = \mathrm{d}H/\mathrm{d}\Delta T$ is the slope of the heating curve. Inserting this expansion in \eqref{eq:app_dyn} and using \eqref{eq:app_ss}, the zeroth-order terms cancel, and the perturbation and its solution read
\begin{align}
\frac{\mathrm{d}\,\delta T(t)}{\mathrm{d}t} &= \gamma_{\rm th}\left[H'(\Delta T^*) - 1\right]\delta T(t) , \label{eq:app_lin}\\
\delta T(t) &= \delta T(0)\, e^{\gamma_{\rm th}\left[H'(\Delta T^*) - 1\right] t} . \label{eq:app_sol}
\end{align}
The perturbation decays, and the steady state is stable, if and only if
\begin{equation}
H'(\Delta T^*) < 1 .
\label{eq:app_crit}
\end{equation}
Physically, a warming $\delta T$ increases the heat losses by $\delta T$ (the unit slope of the cooling line) and the heating by $H'\delta T$. If the losses dominate, the ring cools back, otherwise the extra absorption warms it further and the perturbation grows. This result holds for any heating function, including the nonlinear absorption terms. Because the \ac{FCD} contribution is about three orders of magnitude weaker than the thermo-optic phase shift, the carrier density cannot drive an oscillatory (self-pulsing) instability, and \eqref{eq:app_crit} is sufficient.

To obtain the minimum power threshold inducing bistability analytically, we consider linear absorption only and assume that all the power lost in the ring is absorbed, \mbox{$P_A = P_{\rm in}(1-|S|^2)$}. Near resonance, $1-|S|^2$ is a Lorentzian of peak value $1-|S_{\min}|^2$. Denoting by $\delta\lambda$ the detuning from the cold resonance (or what we also call the relative detuning) and by $\Delta\lambda_{\rm HWHM}$ the resonance half width at half maximum, the heating function becomes
\begin{align}
H(\Delta T) &= \frac{H_0}{1+d_h^2}, \label{eq:app_H}\\
d_h &= \frac{\delta\lambda - \eta_T \Delta T}{\Delta\lambda_{\rm HWHM}}, \label{eq:app_dh}\\
H_0 &= \Gamma_{\rm th} R_{\rm th}\, P_{\rm in} \left(1-|S_{\min}|^2\right) , \label{eq:app_H0}
\end{align}
where $d_h$ is the detuning of the laser from the hot resonance (absolute detuning) in units of $\Delta\lambda_{\rm HWHM}$, and $H_0$ is the temperature rise with the hot resonance exactly on the laser. Its slope is
\begin{equation}
H'(\Delta T) = H_0\, \frac{2d_h}{\left(1+d_h^2\right)^2}\, \frac{\eta_T}{\Delta\lambda_{\rm HWHM}} .
\label{eq:app_Hp}
\end{equation}
With the laser on the blue side of the hot resonance (\mbox{$d_h<0$}), $H'<0$ and the steady state is always stable: heating pushes the resonance away from the laser. With the laser on the red side ($d_h>0$), heating pulls the resonance toward the laser and $H'$ can exceed unity. Using \eqref{eq:app_H} into the steady-state condition \eqref{eq:app_ss} yields a cubic equation in $\Delta T^*$, which has either one or three real roots. When three steady states coexist, the two outer ones satisfy \eqref{eq:app_crit} and the intermediate one does not. In normalized units, \mbox{$y = \eta_T \Delta T^*/\Delta\lambda_{\rm HWHM}$} (thermal shift), \mbox{$d_c = \delta\lambda/\Delta\lambda_{\rm HWHM}$} (cold detuning) and \mbox{$r = \eta_T H_0/\Delta\lambda_{\rm HWHM}$} (on-resonance thermal shift). The steady states are thus the roots of the cubic
\begin{equation}
f(y) = y\left[1 + (d_c-y)^2\right] - r.
\label{eq:app_cubic}
\end{equation}
The bistability threshold is the lowest $r$ for which three roots exist at some detuning. At that point, the three roots merge, i.e.\ $f(y) = f'(y) = f''(y) = 0$. The condition \mbox{$f''(y) = 2y - 4(d_c-y) = 0$} gives $d_c - y = y/2$, then \mbox{$f'(y) = 1 + (d_c-y)^2 - 2y(d_c-y) = 0$} gives $y = 2/\sqrt{3}$ and $d_c = \sqrt{3}$. Finally, $f(y) = 0$ gives $r = 8/3\sqrt{3}$, which corresponds to the classical threshold of dispersive optical bistability~\cite{Gibbs1985,Barulin2024}. Bistability thus requires an on-resonance thermal shift larger than \mbox{$8/(3\sqrt{3})\,\Delta\lambda_{\rm HWHM}$}, and first appears at a cold detuning of $\sqrt{3}\,\Delta\lambda_{\rm HWHM}$ on the red side. The minimum input power inducing bistability can be expressed from \eqref{eq:app_H0}:
\begin{equation}
P_{\rm in,th} = \frac{8}{3\sqrt{3}}\, \frac{\Delta\lambda_{\rm HWHM}}{\eta_T\, \Gamma_{\rm th} R_{\rm th} \left(1-|S_{\min}|^2\right)} .
\label{eq:app_Pth}
\end{equation}
For the studied C-band \ac{MRM}, the parameters of Table~\ref{table:physicalparams} give a thermal resistance $R_{\rm th} = 3.9\times10^{3}$~K/W, i.e.\ $\Gamma_{\rm th} R_{\rm th} = 2.9$~K per mW of absorbed power. The thermal shift coefficient is $\eta_T = 73.9$~pm/K. The resonance has a half width  of \mbox{$\Delta\lambda_{\rm HWHM} = (1-\sigma a)\lambda^2/(4\pi^2 n_g R \sqrt{\sigma a})$ \cite{Bogaerts2012}}, and an on-resonance power transmission $|S_{\min}|^2 = (a-\sigma)^2/(1-\sigma a)^2$. Equation~\eqref{eq:app_Pth} then gives an on-resonance thermal shift of 0.34~nm, i.e.\ a temperature rise of 4.6~K, reached for \mbox{$P_{\rm in,th} = 2.1$~dBm}. The full numerical model, which includes \ac{TPA}, nonlinear \ac{FCA} and \ac{FCD}, and the Kerr effect, gives the same threshold, because these effects remain negligible at this power level.

\end{appendices}

\section*{Acknowledgments}
This work is funded by the Natural Sciences and Engineering Research Council of Canada (NSERC) under grant CRDPJ538381-18 and partially from ALLRP 590551-23 with the support of EXFO and Femtum. We thank Arman Safarnejadian and Zibo Zheng for their technical support and CMC Microsystems for access to MPW services.


\vfill

\end{document}